\documentclass[preprintnumbers, floatfix, showkeys, preprintnumbers, letterpaper, twocolumn, superscriptaddress,nofootinbib]{revtex4-2}
\ifdefined\directlua\else\ifdefined\XeTeXversion\else\pdfoutput=1\fi\fi 
\usepackage{graphicx}
\usepackage[T1]{fontenc}
\usepackage{lmodern}
\usepackage{microtype}
\usepackage{amsmath}
\usepackage{yfonts}
\usepackage{amssymb}
\usepackage{subfigure}
\usepackage{url}
\usepackage{hyperref}
\usepackage{mathtools}
\usepackage{orcidlink}
\usepackage{xcolor}
\usepackage{color}
\usepackage{mathrsfs}
\usepackage{calrsfs}
\usepackage{amsfonts}
\usepackage{tabularx}
\usepackage{latexsym}
\usepackage{ragged2e}
\usepackage{epsfig}
\usepackage{textcomp}
\usepackage{float}

\usepackage{caption}
\DeclareCaptionJustification{justified}{\leftskip=0pt \rightskip=0pt \parfillskip=0pt plus 1fil}
\definecolor{vividviolet}{rgb}{0.62, 0.0, 1.0}
\definecolor{amaranth}{rgb}{0.9, 0.17, 0.31}
\definecolor{palatinateblue}{rgb}{0.15, 0.23, 0.89}
\definecolor{brightpink}{rgb}{1.0, 0.0, 0.5}
\definecolor{cornflowerblue}{rgb}{0.39, 0.58, 0.93}
\definecolor{deepcarminepink}{rgb}{0.94, 0.19, 0.22}
\definecolor{radicalred}{rgb}{1.0, 0.21, 0.37}
\definecolor{goldenpoppy}{rgb}{0.99, 0.76, 0.0}

\hypersetup{ linktoc=all,
	colorlinks, linkcolor={palatinateblue},
	citecolor={brightpink}, urlcolor={amaranth}
}

\graphicspath{{Images/}}

\usepackage[skins,theorems]{tcolorbox}
\tcbset{highlight math style={enhanced,
  colframe=red,colback=white,arc=0pt,boxrule=1pt}}

\def\sideremark#1{\ifvmode\leavevmode\fi\vadjust{\vbox to0pt{\vss
			\hbox to 0pt{\hskip\hsize\hskip1em
				\vbox{\hsize1.3cm\tiny\raggedright\pretolerance10000
					\noindent #1\hfill}\hss}\vbox to8pt{\vfil}\vss}}}%
\def\beq{\begin{equation}}
\def\eeq{\end{equation}}

\newcommand{\Ge}{G_{\mathrm{eff}}}
\newcommand{\dd}{\mathrm{d}}

\begin{document}
\title{Horizon Branches, Geometry, and Thermodynamics of GEVAG-Kerr Black Holes}

\author{Qiao \surname{Qin}}
\email{qinqiao214@student.usm.my}
\affiliation{School of Physics, Universiti Sains Malaysia, 11800 USM, Pulau Pinang, Malaysia.}

\author{Yen Chin \surname{Ong}\orcidlink{0000-0002-3944-1693}}
\email{ongyenchin@nuaa.edu.cn}
\affiliation{Center for the Cross-disciplinary Research of Space Science and Quantum-technologies (CROSS-Q), College of Physics, Nanjing University of Aeronautics and Astronautics, \\29 Jiangjun Road, Nanjing City, Jiangsu Province 211106, China}

\begin{abstract}
We investigate the geometrical and thermodynamic properties of Kerr-like black holes in the generalized entropy and varying-$G$ (GEVAG) framework, where modified horizon entropy determines a horizon-defined effective gravitational coupling that enters each stationary Kerr metric as a constant parameter but varies across a family of solutions. For logarithmic entropy corrections, distinct Kerr geometries can arise from identical input parameters, with branch mergers being distinct from geometric extremality, and with markedly different temperatures and Euclidean embeddability properties; in particular, the relevant geometric spin is $a/(G_{\mathrm{eff}}M)$, rather than $a/(GM)$. Comparing two near-horizon extensions, we show that surface gravity and first-law integrability depend on how the horizon area is continued off the horizon, while the precise interpretation of conserved charges across different solutions remains an open question.
\end{abstract}
\maketitle

\section{Introduction: Horizon Structures Under Generalized Entropy}
General relativity (GR) is closely related to thermodynamics of spacetime. The Jacobson method \cite{9504004} illustrates this connection as it derives Einstein field equations from a thermodynamical approach.
The framework of generalized entropy and varying-$G$ (GEVAG) generalizes Jacobson's approach by replacing the area law with an arbitrary differentiable function $S=f(A)/(4G)$ and thereby obtains a horizon effective coupling $\Ge(A)=G/f'(A)$ instead of just $G$ \cite{Lu2024,Ong2026}. Due to the matter flux\footnote{We use $\mathfrak{Q}$ here since the symbol $Q$ will be used elsewhere later in the manuscript.}
\begin{equation}
\delta \mathfrak{Q} = - \kappa \int_\mathcal{H} \lambda T_{ab} k^a k^b \text{d}\lambda \text{d}A
\end{equation}
through a horizon,
the horizon area is changed by 
\begin{equation}
\delta A = - \int_\mathcal{H} \lambda R_{ab} k^a k^b \text{d}\lambda \text{d}A,
\end{equation}
where $\lambda$ is an affine parameter and $k^a$ is the tangent null vector to the horizon generators. This area change is purely a geometric statement.

The entropy variation is given by $\delta S=\frac{f'(A)}{4G} \delta A$. Then, the Clausius relation $\delta \mathfrak{Q}=T\delta S$, and the temperature identification $T=\kappa/2 \pi$ where $\kappa$ is the surface gravity, together imply
\begin{equation}
-\kappa \int \lambda T_{ab} k^a k^b \text{d}\lambda \text{d}A = - \frac{\kappa}{2\pi} \int \lambda \frac{f'(A)}{4G}  R_{ab} k^a k^b \text{d}\lambda \text{d}A.
\end{equation}
This relation must hold for all null vectors $k^a$. Equating the integrands gives the null-projected relation
\begin{equation}
T_{ab} k^a k^b = \frac{f'(A)}{8\pi G} R_{ab} k^a k^b.
\end{equation}
Since this holds for every null vector, the tensor relation is determined up to a term proportional to the metric. With the horizon coupling held fixed in the local derivation, stress-energy conservation and the contracted Bianchi identity then yield the Einstein-like field equations\footnote{The Ricci scalar is denoted by $\mathfrak{R}$ here since we will use $R$ for another purpose later.}
\begin{equation}
R_{ab} - \frac{1}{2}\mathfrak{R} g_{ab} + \Lambda g_{ab} = 8\pi G_{\text{eff}} T_{ab},
\end{equation}
with $G$ replaced by $\Ge(A)=G/f'(A)$. See also \cite{2602.20430}. For an attempt to generalize this theory to a multi-horizon setting, see \cite{2609.09192}.

Note that the effective coupling is defined at the horizon. It enters the stationary vacuum metric as a constant parameter (a ``horizon dressing''), not as a bulk field with a radial profile.
For what this entails for the observed ``gravitational constant'', see the Discourse \cite{Ong2026}.
This is quite different from theories in which $G$ can vary either as a function of time, or as a function of space $G(r)$. In \cite{Ong2026}, the entropy-gravity correspondence (EGC) approach was re-interpreted as a theory with just such a bulk-varying $G(r)$ and compared to GEVAG. Originally EGC was developed for static, spherically symmetric metrics in Ref.\cite{AnandMatter} but did not employ the effective spatially varying-$G$ interpretation. Subsequent studies have examined optical and thermodynamic-topological signatures \cite{AnandOptical}, charged AdS configurations and holographic topological charges \cite{AnandHolographic}, and a nonlocal effective representation \cite{JusufiAnandNonlocal}. These developments concern reconstructed radial geometries and are not equivalent to the fixed horizon coupling of GEVAG. For a recent different approach to construct a gravity theory from generalized entropy, see, e.g., Ref.\cite{2610.19106}.

One crucial difference between EGC and GEVAG, as discussed in detail in \cite{Ong2026}, is best illustrated with a specific example. Consider the Schwarzschild-like solution in GEVAG, for which the R\'enyi entropy \cite{1309.4261,1511.06963}
\begin{equation}\label{renyi}
S_R(A) \equiv \frac{1}{\eta}\ln\left(1+\frac{\eta A}{4 G}\right), ~\eta>0,
\end{equation}
is used in place of the usual Bekenstein-Hawking area law. 
Using $\Ge(A)=G/f'(A)$ in GEVAG, we note that
\begin{equation}\label{5}
G^\text{GEVAG}_\text{eff}=G\left(1+\frac{\eta A}{4G}\right).
\end{equation}
Since the area is $A=16\pi G_\text{eff}^2M^2$, we obtain a quadratic equation in $G_\text{eff}$:
\begin{equation}
4\pi \eta M^2 G_\text{eff}^2 -G_\text{eff}+G=0.
\end{equation}
This then gives us two possible values of $G_\text{eff}$:
\begin{equation}
G_\text{eff} =\frac{1\pm \sqrt{1-16\pi \eta G M^2}}{8\pi \eta M^2}.
\end{equation}
Therefore there are two \emph{branches} of possible solution. The ``GR branch'' that recovers GR in the small correction limit corresponds to the negative sign in front of the square root. 

On the other hand, in EGC, we promote Eq.(\ref{5}) to a radial function
\begin{equation}
G^\text{EGC}_\text{eff}(r) =G\left(1+\frac{\pi \eta r^2}{G}\right), 
\end{equation}
for all admissible values of $r$.
The metric function is then
\begin{equation}\label{metricr}
F_\text{EGC}(r)=1-\frac{2M}{r}\left(G+\eta \pi r^2\right) = 1-\frac{2GM}{r}-2\pi\eta M r.
\end{equation}
Interestingly, the same metric function was independently obtained by Czinner and Iguchi \cite{2504.16705}
by requiring the thermodynamic R\'enyi temperature to coincide with the geometrical Hawking temperature.
They interpreted the resulting spacetime as a Kiselev-type black hole surrounded by an anisotropic fluid. This provides another example of how identical geometries can arise from different theoretical motivations.

This metric gives rise to \emph{two horizons} when $0<16\pi\eta GM^2<1$:
\begin{equation}
r_{\pm} = \frac{1\pm \sqrt{1-16\pi \eta GM^2}}{4\pi \eta M}.
\end{equation}
The inner horizon has the behavior 
\begin{equation}
r_- = 2GM + O(\eta), 
\end{equation}
which recovers the GR Schwarzschild horizon as $\eta\to 0$.

Thus, in general, as in the case of R\'enyi entropy, GEVAG interprets the possible $G_\text{eff}$'s as separate branches, each of which is an asymptotically flat geometry. On the other hand, EGC treats $G_\text{eff}$ as a function in a single spacetime, which in general gives rise to a non-asymptotically flat geometry with multiple horizons. The readers should keep this in mind as we explore the Kerr-like geometry in this work. Indeed, the Kerr-like solution reveals some subtleties that are not present in the simplest Schwarzschild case. 
The horizon condition becomes a nonlinear self-consistency equation, in the sense that its algebraic roots can describe \emph{different} candidate geometries, and repeated roots \emph{do not} necessarily signal geometrical extremality of a single spacetime. In addition, rotation makes the first law a relation on a two-variable state space, so its integrability is nontrivial. 

The thermodynamic consistency of black holes endowed with generalized entropies has been a subject of considerable discussion and debate in the literature. In particular, replacing the Bekenstein--Hawking entropy while retaining the usual identifications of temperature and thermodynamic energy can lead to inconsistencies \cite{2109.05315}. Possible resolutions have been explored both in the
context of modified gravity \cite{2207.07905} and from the perspective of equilibrium conditions in nonextensive thermodynamics \cite{2208.04473}. In GEVAG, the modification of entropy is accompanied by a modification of the gravitational coupling and hence the horizon geometry. Nevertheless, as we shall see, this does not automatically guarantee the integrability of the conventional first law.

In this work, we will instead study the well-motivated logarithmic correction to the area law, which has been derived from various quantum gravity programs. In \cite{2505.07972}, it was shown that when the logarithmic correction to horizon entropy is considered, GEVAG-Schwarzschild solution reproduces the same Hawking temperature obtained under the standard generalized uncertainty principle (GUP) framework \cite{0106080}. That temperature is known to be peculiar because it remains nonzero at the minimum mass, beyond which the temperature becomes imaginary. In an attempt to resolve this issue, a near-horizon extension of GEVAG was introduced in \cite{2604.01286}. Known as the NH-GEVAG, this differs from the original horizon-only GEVAG, or H-GEVAG, by allowing $G_\text{eff}$ to be defined not only on the horizon, but in the $\varepsilon$-neighborhood of the horizon. In \cite{Ong2026}, it is established that while the thermodynamic energy $E$ in the first law $\dd E =T \dd S$ can be very complicated in H-GEVAG, it recovers the standard result $E=M$, but up to an additive constant, in NH-GEVAG. For the positive logarithmic entropy correction, the near-horizon prescription modifies the Hawking temperature so that it vanishes as the black hole approaches the nonzero minimum mass imposed by the horizon self-consistency condition. Unlike the H-GEVAG or conventional positive-parameter GUP result, the endpoint therefore has zero temperature. Under the usual semiclassical evaporation approximation, the approach to this minimum-mass configuration takes infinite time, yielding an effective black hole remnant \cite{2604.01286}. 

Renormalization-group-improved Kerr metrics provide an earlier example in which the horizon structure, definitions of conserved charges, and identification of thermodynamic temperature require care once the gravitational coupling is allowed to run \cite{ReuterTuiran2011}. Of course, their radial improvement should not be identified with the horizon-fixed coupling of H-GEVAG.

Closely related questions about horizon-area-dependent couplings and the constraints on the integrability of the first law already arise in the context of quantum-improved Kerr spacetime \cite{Chen2022,Chen2024}. Note that the resemblance between the GEVAG gravitational coupling for the logarithmic corrected entropy\footnote{Hereinafter we may sometimes refer to this simply as ``logarithmic entropy'', for simplicity.}, and that considered by Chen \emph{et al.} using asymptotic safe gravity, was already identified in the original GEVAG paper \cite{Lu2024}. In this work, when we study the Kerr-like solution in GEVAG, it would be natural to make further comparisons to the quantum-improved Kerr spacetime. Indeed, an additional issue is how to continue the Kerr horizon area \emph{infinitesimally} off the horizon for NH-GEVAG. The results obtained by simply promoting the horizon radius $r_+$ to $r \in (r_+, r_+ + \varepsilon)$, $0<\varepsilon \ll 1$, in $4\pi(r^2+a^2)$ differ from those obtained using the proper area of nearby Boyer--Lindquist 2-surfaces. This precise distinction, and its consequences for thermodynamic consistency, were already discussed by Chen \emph{et al.} \cite{Chen2022}. 

We will work with general $f(A)$ before specializing to logarithmic entropy. We use units $\hbar=c=k_B=1$ but keep $G$ explicit. A useful reference for our notation and conventions used in the subsequent chapters is provided in Appendix~\ref{app:notation}.

\section{Kerr geometries and the self-consistency equation}\label{II}
Let $R$ denote a selected horizon radius and define
\begin{equation}
 x\equiv R^2+a^2,~q(A_H)\equiv f'(A_H),~\Ge=\frac{G}{q(A_H)},~ \mu\equiv \Ge M.
 \label{eq:defs}
\end{equation}
(The reason we use $R$ in place of $r_+$ will become clear later.)
Then the horizon expression is 
\begin{equation}
A_H=4\pi x,
\end{equation}
and the rotation parameter is still the same as in usual GR, namely $a=J/M$.
The H-GEVAG vacuum solution is an ordinary Kerr metric with the usual Boyer--Lindquist metric functions, at fixed $a$,
\begin{equation}
 \Sigma(r,\theta)=r^2+a^2\cos^2\theta,\qquad \Delta_H(r)=r^2-2\mu r+a^2.
 \label{eq:deltaH}
\end{equation}
At fixed input $M$, the area dependence of $\mu$ enters through $\Ge(A_H)$. Both $M$ and the selected horizon value of $\Ge$ are held fixed under differentiation with respect to $r$ \emph{in each individual geometry}. However, it varies across the space of possible solutions. It is important to emphasize that in GEVAG, there is no assumption that $\Ge\to G$ at infinity. The constant $G$ sets the normalization of the entropy prescription and enters $\Ge=G/f'(A_H)$, but the stationary metric does not independently determine it. The asymptotic metric determines $\mu=\Ge M$ and $\mu a=\Ge J$, but not $G$ itself. For a detailed discussion on what we actually measure as the ``gravitational coupling'', see the Discourse \cite{Ong2026}.

In this work, we adopt a solution-dependent normalization of the mass and angular momentum parameters. More precisely, as already mentioned, for each selected H-GEVAG geometry, the horizon-defined $\Ge$ enters the Kerr metric as a single constant parameter. Consequently, applying the usual Kerr normalization of asymptotic charges with $G$ replaced by $\Ge$ \emph{formally} identifies the mass and angular momentum as $M=\mu/\Ge$ and $J=Ma$, respectively. The term ``solution-dependent'' emphasizes that different members of the solution family may have different values of $\Ge$, determined self-consistently by their respective horizon areas. Thus, while this normalization is natural for each individual stationary geometry, it leaves open how the corresponding conserved charges should be defined and compared \emph{across} solutions with different effective couplings. In particular, variations satisfy 
\begin{equation}\label{dmu}
\dd\mu=\Ge\,\dd M+M\,\dd\Ge,
\end{equation} 
so changes in the effective coupling cannot generally be neglected. The precise status of $M$ and $J$ as conserved charges, especially when comparing solutions with different effective couplings, therefore warrants further investigation. We shall return to some of the associated physical questions in the Discussion.

The horizon equation gives $x=2\mu R$ and hence
\begin{equation}
M=\frac{xq(A_H)}{2GR},\qquad J=Ma.
 \label{eq:massstate}
\end{equation}
Eliminating $\mu$ gives us the horizon \emph{self-consistency function}
\begin{equation}
 \mathcal{F}(R;M,a)\equiv (R^2+a^2)f'(4\pi(R^2+a^2))-2GMR=0.
 \label{eq:selfcons}
\end{equation}
Note that this is not the same as the radial function $\Delta_H(r)$ of the metric that determines the horizon locations. When moving from one root of $\mathcal{F}$ to another at fixed input $M$ and $a$, the coupling and hence the constant $\mu$ can change. For any selected candidate $R$, its associated fixed Kerr metric has 
\begin{equation}
 \Delta_H(r)=(r-R)\left(r-\frac{a^2}{R}\right),\qquad
 r_+^{(\mu)}r_-^{(\mu)}=a^2.
 \label{eq:factor}
\end{equation}
Thus the candidate is an \emph{outer} horizon only when $R\geqslant |a|$, in addition to the usual requirement that $R>0$ and $q>0$. 
When both candidates satisfy these conditions, each is the outer horizon of its own fixed-$\mu$ geometry. The inner horizon of each geometry is then determined by Eq.\eqref{eq:factor}.

In fact, we should distinguish two different notions of degeneracy.
For a fixed Kerr geometry, its geometric extremality is given by the equation\footnote{Subscript $e$ emphasizes these are associated to geometric extremality.} $\Delta_H(R_e)=\partial_r\Delta_H(R_e)=0$ at constant $\mu$, giving $R_e=\mu=|a|$. For $a>0$\footnote{We shall take $a\geqslant0$ without loss of generality.}, this requires
\begin{equation}
 a_e f'(8\pi a_e^2)=GM.\label{eq:geoext}
\end{equation}
But merging \emph{solutions} of Eq.\eqref{eq:selfcons} satisfy $\mathcal F=\partial_R\mathcal F=0$ with $M,a$ fixed while the horizon coupling is varied. Indeed, for a geometrically extremal candidate,
\begin{equation}
 \left.\partial_R\mathcal F\right|_{R=a,\,GM=af'(8\pi a^2)}
 =16\pi a^3 f''(8\pi a^2).
 \label{eq:deriv}
\end{equation}
For nonzero $f''$ the two notions thus generally differ. This is the distinction between a degenerate horizon of \emph{one metric} and a multiple root of an equation selecting \emph{different metrics}.

\section{Logarithmic entropy: \\the admissible branches and their geometries}
Consider the logarithmic entropy given by
\begin{equation}
S = \frac{f(A)}{4G},  \quad f(A)=A+c_1\ln(A/G).
\end{equation}
Logarithmic corrections to black-hole entropy can arise from quantum fluctuations, with their coefficients and interpretation depending on the underlying theory and thermodynamic ensemble \cite{Sen2013}. Here $c_1$ is treated as a phenomenological parameter, not fixed by a particular microscopic calculation.

In addition, logarithmic entropy corrections and the corresponding corrected temperature for stationary black holes, including Kerr, were previously obtained by Banerjee and Modak using quantum tunnelling together with the exact-differential condition on entropy \cite{BanerjeeModak2009}. Building on that analysis, Banerjee, Modak and Samanta investigated log-corrected Kerr heat capacities and thermodynamic phase behaviour, in particular the thermal response with fixed angular velocity \cite{BanerjeeModakSamanta2010}. However, those treatments retain the underlying Kerr horizon relation, unlike the H-GEVAG geometries studied here.

Denote also 
\begin{equation}
\alpha\equiv \frac{c_1}{4\pi},\quad q(A_H)=1+\frac{\alpha}{R^2+a^2},\quad m\equiv GM>0.
 \label{eq:log}
\end{equation}
We use the dimensionless nominal spin $\chi\equiv a/m=a/(GM)$ and logarithmic correction parameter $\bar\alpha\equiv\alpha/m^2$ throughout.
The self-consistency equation reduces exactly to
\begin{equation}
 R^2-2mR+a^2+\alpha=0,\qquad
 R_{\rm u,l}=m\pm\sqrt{m^2-a^2-\alpha}.
 \label{eq:roots}
\end{equation}
Here the subscripts `u' and `l' label the \emph{upper and lower algebraic branches}, instead of the inner and outer horizons of a fixed geometry. Each candidate determines
\begin{equation}
 \mu(R)=\frac{R^2+a^2}{2R}=m-\frac{\alpha}{2R},\quad
 q(A_H)=\frac{2mR}{R^2+a^2}>0.
 \label{eq:mulog}
\end{equation}
The product of the two roots in Eq.\eqref{eq:roots} is 
\begin{equation}
 R_{\rm u} R_{\rm l} = a^2+\alpha,
\end{equation}
whereas the geometric roots of a single fixed-$\mu$ Kerr metric satisfy the usual product $a^2$. 
They are therefore not, in general, horizons of one spacetime.

\begin{figure}[t]
\centering\includegraphics[width=1.0\linewidth]{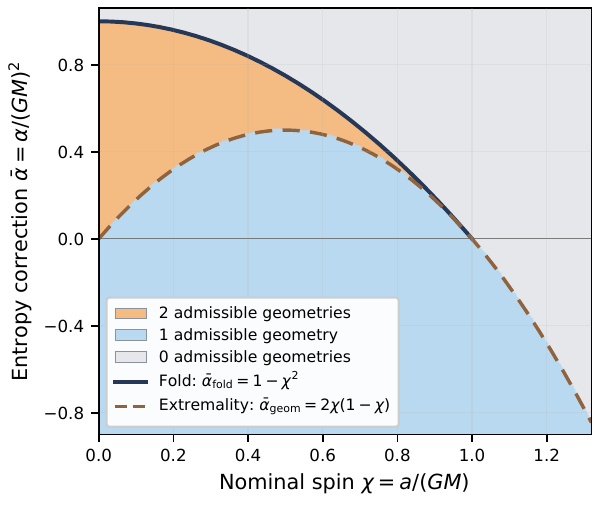}
\caption{Count of distinct admissible outer-horizon geometries in the dimensionless parameter space $(\chi,\bar\alpha)$ for logarithmic entropy black holes in H-GEVAG. The self-consistency fold $\bar\alpha=1-\chi^2$ and the geometric-extremality boundary $\bar\alpha=2\chi(1-\chi)$ do not coincide. Admissibility is checked for each candidate separately. Note that at around $a/GM=1$ two geometries can be allowed, but the region is too thin to be visible in this plot. See Fig.\eqref{fig:bracnheszoom} instead for a zoom-in plot.}\label{fig:branches}
\end{figure}

\begin{figure}[t]
\centering\includegraphics[width=0.92\linewidth]{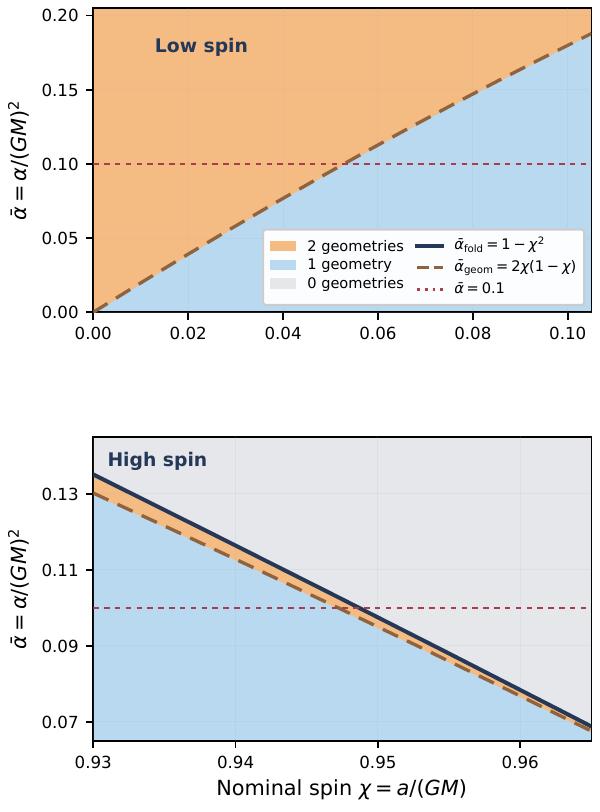}
\caption{
Magnified views of the low-spin (top) and high-spin (bottom)
regions of the H-GEVAG Kerr branch diagram near the
geometric-extremality boundary
$\alpha_{\rm geo}=2a(GM-a)$ and the self-consistency
fold $\alpha_{\rm fold}=(GM)^2-a^2$.
The solid and dashed curves denote the fold and
geometric-extremality boundaries, respectively.
The orange, blue, and gray regions correspond to two,
one, and zero admissible geometries.
The horizontal dotted line illustrates the fixed value
$\alpha/(GM)^2=0.1$.
Interestingly, as the dimensionless spin $a/(GM)$ increases
at fixed $\alpha$, the number of admissible geometries
changes non-monotonically, with two distinct two-geometry
intervals separated by a one-geometry region.
The high-spin interval is particularly narrow because
$\alpha_{\rm fold}-\alpha_{\rm geo}=(GM-a)^2$. The narrow strip closes up at the self-consistency fold.
}
\label{fig:bracnheszoom}
\end{figure}

In units $m=1$, with $0<a<1$, two \emph{distinct outer-horizon geometries} exist precisely in the region
\begin{equation}
 2a(1-a)\leqslant \alpha<1-a^2.
 \label{eq:tworegion}
\end{equation}
The lower boundary places the lower candidate at geometric extremality $R_{\rm l}=a$, whereas the upper boundary is the ``self-consistency fold'' where $R_{\rm u}=R_{\rm l}=1$. At that fold there is only one geometry. For $a>1$, an admissible upper branch with no Kerr counterpart at the same nominal $(M,a)$ can exist when $\alpha\leqslant 2a(1-a)<0$. The branch counts shown in Fig.\eqref{fig:branches} and Fig.\eqref{fig:bracnheszoom} are obtained by checking whether each candidate is real, strictly positive, and $R\geqslant a$, with $q(A_H)>0$.

Geometric extremality instead gives us the quadratic equation
\begin{equation}
 a_e^2-ma_e+\frac\alpha2=0,\qquad
 a_{e,\pm}=\frac{m\pm\sqrt{m^2-2\alpha}}2,
 \label{eq:logext}
\end{equation}
where the plus-sign root is GR-connected, while for $0<\alpha\leqslant m^2/2$ the minus-sign root provides the low-spin geometric-extremality edge of the lower-radius branch. In comparison, the algebraic fold sits at $a_{\rm fold}=\sqrt{m^2-\alpha}$. For small $\alpha$, series expansion yields
\begin{align}
a_{e,+}&=m-\frac\alpha{2m}-\frac{\alpha^2}{4m^3}+O(\alpha^3),\\
 a_{\rm fold}&=m-\frac\alpha{2m}-\frac{\alpha^2}{8m^3}+O(\alpha^3).
\end{align}
At a positive-$\alpha$ fold, $R=m$, $a^2=m^2-\alpha$, and $\mu=m-\alpha/(2m)$. The two fixed-geometry Kerr horizons are
\begin{equation}
 r_+^{(\mu)}=m,\quad r_-^{(\mu)}=m-\frac\alpha m,
\end{equation}
so its H-GEVAG surface gravity is nonzero, and is given explicitly by
\begin{equation}
 \kappa_{\rm H,fold}=\frac{\alpha}{2m(2m^2-\alpha)}>0, \quad \text{where}\quad0<\alpha<m^2.
 \label{eq:kfold}
\end{equation}
A family of self-consistent solutions can therefore terminate without a degenerate horizon of its fixed Kerr metric.

As $a\to0$ at fixed $0<\alpha<m^2$, these two branches smoothly approach distinct H-GEVAG Schwarzschild geometries, with horizon radii
$R_{\rm u,l}=m\pm\sqrt{m^2-\alpha}$ and effective couplings $G_{\rm eff}^{\rm(u,l)}/G=R_{\rm u,l}/(2m)$, respectively.
Both satisfy the horizon self-consistency condition, but the two branches exhibit different limiting behaviors as $\alpha\to 0^+$. The upper branch approaches the ordinary GR Schwarzschild solution, but the lower branch satisfies
$R_{\rm l}\sim\alpha/(2m)$ and
$G_{\rm eff}^{\rm(l)}/G\to0$.
The latter is therefore nonperturbative relative to the finite-radius GR solution if the logarithmic term is understood as the first correction in a large-area expansion, since $\alpha/R_{\rm l}^2\to\infty$ in that limit.
This does not by itself exclude the lower branch, although its physical interpretation may depend on the regime of validity of
the chosen generalized entropy.

Before moving on to thermodynamics, we briefly consider the isometric embedding of the horizon into Euclidean $\Bbb{R}^3$. For a selected H-GEVAG geometry, the horizon two-metric retains the usual Kerr form, and its Gaussian curvature as a function of the ``latitude'' angle $\theta$ is
\begin{equation}
K(\theta)=\frac{(R^2+a^2)(R^2-3a^2\cos^2\theta)}
{(R^2+a^2\cos^2\theta)^3}.
\label{eq:embedcurvature}
\end{equation}
As for ordinary Kerr geometry in GR \cite{Smarr1973}, a smooth global axisymmetric isometric embedding into $\Bbb{R}^3$ is possible only when $R\geqslant\sqrt{3}a$; otherwise the Gaussian curvature is negative near the poles. Using $R^2-2\mu R+a^2=0$, this is equivalent to
\begin{equation}
\widetilde\chi\equiv\frac{a}{\mu}=\frac{a}{G_{\mathrm{eff}}M}
\leqslant\frac{\sqrt{3}}{2}.
\label{eq:embedgeospin}
\end{equation}
One should therefore be cautious when interpreting the rotation parameter $a$ by itself, or even the ratio $a/(GM)$, as measures of how rapidly a H-GEVAG black hole is spinning. The Kerr geometry of each selected solution is governed by the \emph{effective} mass parameter $\mu=G_{\mathrm{eff}}M$, which changes from one self-consistent branch to another. In the following, $\widetilde\chi$ refers to the intrinsic dimensionless Kerr spin. The advantage of using $a/\mu$ over $a/(GM)$ can be readily seen in the following calculations. The NH prescriptions share the same induced horizon metric at a selected radius, but the following global branch classification refers to the complete H-GEVAG Kerr geometries.

\begin{figure*}[t]
\centering
\includegraphics[width=0.93\textwidth]{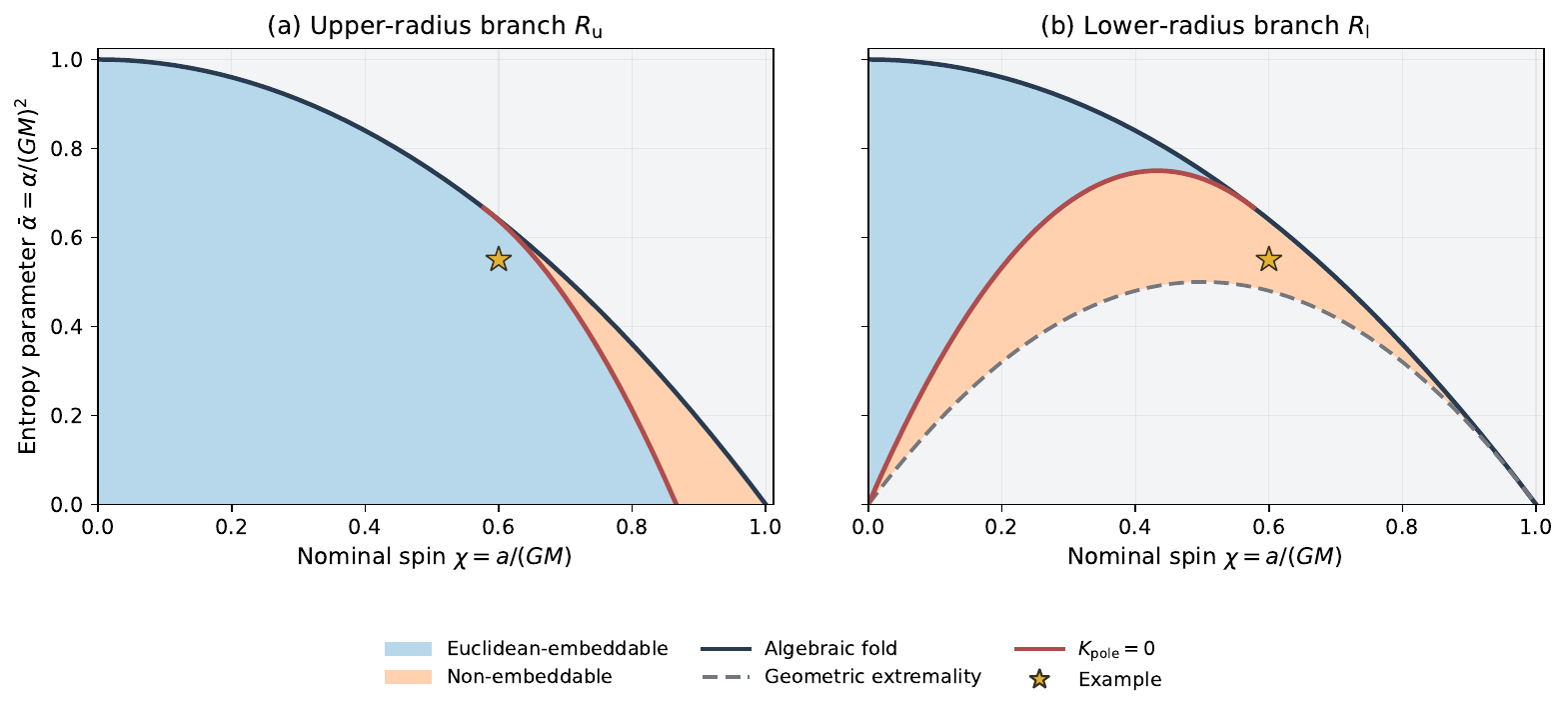}
\caption{Regions permitting (light blue) or forbidding (light orange) a smooth global axisymmetric isometric embedding of the H-GEVAG Kerr horizon into Euclidean $\Bbb{R}^3$, in the nominal-spin variables $\chi=a/(GM)$ and $\bar\alpha=\alpha/(GM)^2$, for $\bar\alpha\geqslant0$. The left plot corresponds to the upper-radius branch, while the right panel corresponds to the lower-radius branch. The dark solid curve is the self-consistency fold $\bar\alpha=1-\chi^2$, the gray dashed curve is lower-branch geometric extremality $\bar\alpha=2\chi(1-\chi)$, and the red curve marks vanishing polar Gaussian curvature $\bar\alpha=2\sqrt{3}\chi-4\chi^2$. The light gray background is outside the admissible domain of the corresponding branch. Stars denote our example; they have the same input parameters $(\chi,\bar\alpha)=(0.6,0.55)$ on two geometrically distinct horizons.}
\label{fig:embednominal}
\end{figure*}

For logarithmic entropy, the nominal and geometric spins are related by $\widetilde\chi=\chi f'(A_H)=\chi[1+\alpha/(R^2+a^2)]$. The selected radius $R$ thus enters the conversion between the two spins. At the embedding threshold $R=\sqrt{3}a$, Eq.\eqref{eq:embedgeospin} gives $\chi+\bar\alpha/(4\chi)=\sqrt{3}/2$. The corresponding nominal spins are
\begin{equation}
\chi_{\mathrm{emb},\pm}
=\frac{\sqrt{3}\pm\sqrt{3-4\bar\alpha}}{4}.
\label{eq:embednominal}
\end{equation}
The signs in Eq.\eqref{eq:embednominal} label the roots of the embedding condition. Their assignment to horizon branches follows from Eq.\eqref{eq:roots}: the upper branch requires $R=\sqrt{3}a\geqslant m$, or $\chi\geqslant1/\sqrt{3}$. For each fixed $0\leqslant\bar\alpha\leqslant2/3$, this branch attains the threshold at $\chi=\chi_{\mathrm{emb},+}(\bar\alpha)$. At $\bar\alpha=2/3$ the threshold meets the self-consistency fold at $\chi=1/\sqrt{3}$, corresponding to $\widetilde\chi=\sqrt{3}/2$. For larger $\bar\alpha$, the upper branch remains embeddable throughout its admissible domain. For $2/3<\bar\alpha<3/4$, both nominal-spin roots belong to the lower branch: as $\chi$ increases, this branch loses and then recovers embeddability. These features are shown in Fig.\eqref{fig:embednominal}, where each root has been checked for outer-horizon admissibility $R\geqslant a$.

For instance, at $a/(GM)=0.6$ and $\bar\alpha=0.55$, the admissible radii are $R_{\rm u}/(GM)=1.3$ and $R_{\rm l}/(GM)=0.7$. Although both have the same nominal spin, their effective mass parameters are $\mu_{\rm u}/(GM)\simeq0.788$ and $\mu_{\rm l}/(GM)\simeq0.607$, giving $\widetilde\chi_{\rm u}\simeq0.761$ and $\widetilde\chi_{\rm l}\simeq0.988$, respectively. The upper-radius horizon is therefore Euclidean-embeddable, while the lower-radius horizon is not: geometrically the latter is an almost extremal Kerr horizon, despite its seemingly moderate nominal spin.

\begin{figure*}[t]
\centering
\includegraphics[width=0.93\textwidth]{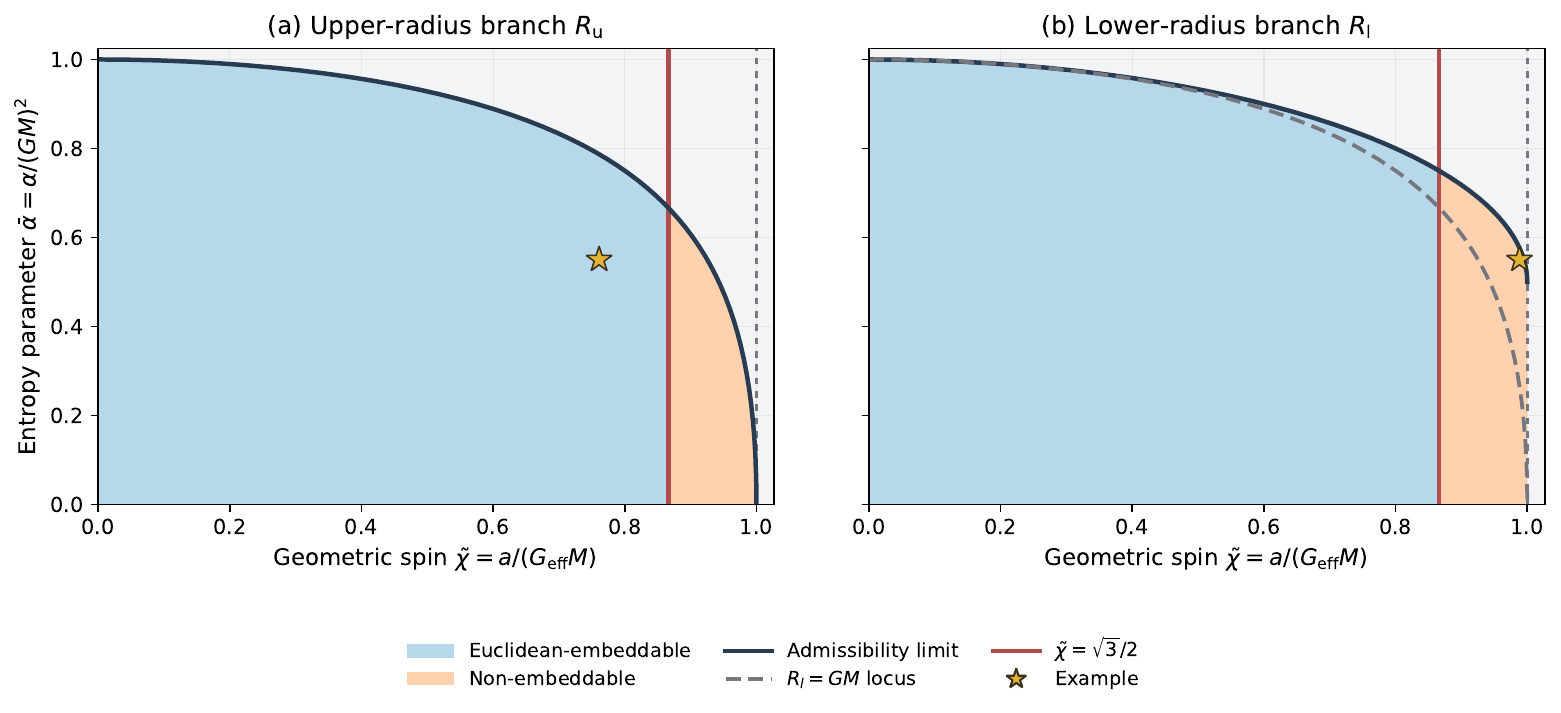}
\caption{The corresponding embedding regions in the geometric-spin variables $\widetilde\chi=a/(G_{\mathrm{eff}}M)=a/\mu$ and $\bar\alpha=\alpha/(GM)^2$, for $\bar\alpha\geqslant0$. The color scheme is as in Fig.\eqref{fig:embednominal}. The vertical red line at $\widetilde\chi=\sqrt{3}/2$ is the ordinary Kerr embedding threshold for both branches, while the gray dotted line at $\widetilde\chi=1$ marks geometric extremality. The dark solid curves are the boundaries of the mapped admissible domains; the gray dashed curve in the right panel is the locus $R_{\rm l}=GM$ and should not be interpreted as a coexistence boundary at fixed nominal spin. The stars are the two branches at the same nominal parameters $(a/(GM),\bar\alpha)=(0.6,0.55)$, mapped to different geometric spins.}
\label{fig:embedgeometric}
\end{figure*}

The same phase diagram in the variable $\widetilde\chi=a/(G_{\mathrm{eff}}M)$ is shown in Fig.(\ref{fig:embedgeometric}). The embedding boundary is now the universal straight line $\widetilde\chi=\sqrt{3}/2$ for both branches; what remains branch-dependent is the admissible domain. Specifically, writing $\zeta=\sqrt{1-\widetilde\chi^2}$, for positive $\bar\alpha$ these domains obey $\bar\alpha\leqslant2\zeta/(1+\zeta)$ on the upper-radius branch and $\bar\alpha\leqslant(1+\zeta)/2$ on the lower-radius branch. The two stars consequently lie at different horizontal coordinates in Fig.\eqref{fig:embedgeometric}. Therefore, the unexpectedly ``early'' loss of embeddability in nominal-spin variables reflects a misleading choice of normalization rather than any modification of the intrinsic Kerr embedding criterion.

\section{First law: H-GEVAG and NH-GEVAG for general $f(A)$}
For a general entropy function, consider again $x=R^2+a^2$, $A=A_H=4\pi x$, $q=f'(A_H)$, and use the state-space functions
\begin{equation}
 M=\frac{xq}{2GR},\quad J=Ma,\quad
 S=\frac{f(A)}{4G},\quad \Omega_H=\frac{a}{x}.
 \label{eq:state}
\end{equation}
All state-space differentials in this section keep the entropy functional $f$ and its parameters (such as $c_1$) fixed, even though $q=f'(A_H)$ and $\Ge$ change with the horizon area.
In H-GEVAG, $\mu$ is radially constant within each selected stationary geometry, and hence the calculation of the surface gravity, which involves a radial derivative, does not give rise to new terms. The consequence is that the Hawking temperature is the ordinary fixed-metric Kerr expression
\begin{equation}
 T_{\rm H}=\frac{R^2-a^2}{4\pi Rx}.
 \label{eq:TH}
\end{equation}
An independent state-space variation (allowing $q$ to vary from one solution to another) establishes the modified first law of black hole thermodynamics:
\begin{equation}
 \dd M=T_{\rm H}\dd S+\Omega_H\dd J+\frac{R}{2G}\dd q.
 \label{eq:identity}
\end{equation}
The extra term is not a radial running of the black hole entropy \emph{within} the spacetime. It is the variation of the state-dependent horizon coupling \emph{across} black-hole solutions. In terms of the one-form $\omega_{\rm H}=T_{\rm H}\dd S+\Omega_H\dd J$, we can check that its differential is
\begin{equation}
 \dd\omega_{\rm H}=-\frac{4\pi a}{G}f''(A)\,\dd R\wedge\dd a.
 \label{eq:nonclosed}
\end{equation}
Thus, for rotating configurations and nonlinear $f$, the conventional two-term H-GEVAG first law is generally nonintegrable under the assumed definitions of angular momentum and horizon angular velocity. However, this is \emph{not} a proof of inconsistency, since Eq.\eqref{eq:identity} exhibits an exact extended variation formula, and an underlying phase-space derivation might be able to supply extra conjugate variables or boundary terms. The point we wish to emphasize is that, in the nonrotating case the parameter space becomes one-dimensional, so such a two-variable integrability obstruction is invisible, and one can always find a thermodynamic energy such that the first law $\dd E=T_{\rm H}\dd S$ holds \cite{Lu2024,Ong2026}.

The obstruction encountered here is distinct from the thermodynamic consistency issues usually discussed within the context of spherically symmetric black holes with generalized entropies \cite{2109.05315,2207.07905,2208.04473}. Even if one allows the thermodynamic energy to differ
from the mass parameter, the nonclosure of $\omega_{\rm H}$ implies that no such energy can be defined as a state function on an open two-dimensional region of the rotating state space, without modifying at least one of the assumed thermodynamic quantities or introducing additional terms in the first law. \emph{Rotation exposes a thermodynamic obstruction that spherical symmetry conceals.}

For NH-GEVAG, in which the effective gravitational coupling is extended to the near-horizon region,
one needs to specify the coupling's first radial derivative only in an infinitesimal neighborhood of the chosen horizon. 
We shall adopt the following prescription for the first-order near-horizon behavior of the effective gravitational coupling:
\begin{flalign}
&\Ge^{(\varepsilon)}(r)=\frac{G}{f'(4\pi(r^2+a^2))},~\text{such that}\\ 
&\Delta^{(\varepsilon)}_{\rm NH}(r)=r^2+a^2-2Mr\Ge^{(\varepsilon)}(r);~\text{where}~ |r-R|<\varepsilon,
 \label{eq:germ}
\end{flalign}
with $M$ and $a$ fixed for this local radial derivative.

Since the extension is only in the near-horizon region, this remains a \emph{local surface-gravity prescription}, and should not be understood as an EGC-type \emph{global} radial extension. Importantly, the function $4\pi(r^2+a^2)$ is an analytic continuation of the Kerr \emph{horizon-area expression}, which is not the same as the proper area of constant-$r$ sections. We shall call this the \emph{simple-area prescription}. The temperature at the selected horizon is
\begin{equation}
 T_{\rm NH}=T_{\rm H}+2R\frac{f''(A)}{f'(A)}.
 \label{eq:TNH}
\end{equation}
Here $T_{\rm NH}\equiv T_{\rm NH}^{(A)}$ denotes the signed local surface-gravity quantity $\kappa_{\rm NH}/(2\pi)$ for the simple-area prescription. Negative values of $T_{\rm NH}$ are not assumed to represent conventional Hawking emission. It may be tempted to interpret the horizon associated with negative temperature as an inner horizon, but because NH-GEVAG is only a local extension this cannot be done. This should be distinguished with the naive EGC-version that we discuss later in Subsec.(\ref{NaiveEGC}).

Using the prescription above, we can check that NH-GEVAG satisfies $(T_{\rm NH}-T_{\rm H})\dd S=(R/2G)\dd q$, and hence unlike H-GEVAG, the usual form of the first law is recovered:
\begin{equation}
 \dd M=T_{\rm NH}\dd S+\Omega_H\dd J.
 \label{eq:firstlawNH}
\end{equation}
For general differentiable $f$ this defines the thermodynamic energy locally as
\begin{equation}
 E_{\rm NH}=M+C.\label{eq:E}
\end{equation}
This is an integrable first-law identity for the selected simple-area NH prescription and the inherited state-space variables $M,J$. Since the NH continuation is local, it does not independently define asymptotic conserved charges or a global evaporating spacetime.
Note that the integration constant $C$ is not fixed by the first law, even if one particular physical normalization would make it vanish. The existence of a continuous black-hole-to-Minkowski limit cannot simply be assumed (for example, a black hole remnant may exist at the Planck scale, and so the spacetime never becomes Minkowskian). In addition, the allowed state-space domain and the behavior of the selected branch must be checked before imposing such a normalization. This result generalizes the Schwarzschild NH-GEVAG integrability observation in Ref.\cite{Ong2026} under the simple-area prescription. As we shall demonstrate next, this is not an extension-independent result.

The Hawking temperature in NH-GEVAG can also be expressed as 
\begin{equation}
 T_{\rm NH}=\frac{\partial_R\mathcal F(R;M,a)}{4\pi x f'(A_H)}.
 \label{eq:foldTNH}
\end{equation}
A self-consistency fold therefore has zero signed NH surface gravity. Nevertheless Eq.\eqref{eq:kfold} shows that its constant-coupling H-GEVAG geometry can remain nonextremal.  

For logarithmic entropy, using $R^2+a^2+\alpha=2mR$, the NH temperature simplifies to
\begin{equation}
 T_{\rm NH}(R)=\frac{R-m}{4\pi mR},\qquad
 T_{{\rm NH},\rm u/l}=\pm\frac{\sqrt{m^2-a^2-\alpha}}{4\pi mR_{\rm u/l}}.
 \label{eq:TNHlog}
\end{equation}
The lower branch has negative \emph{signed surface gravity} under this local continuation. While the same self-consistent radius can be an admissible outer horizon of its own fixed-coupling H-GEVAG Kerr spacetime, its simple-area NH derivative has the opposite sign. This sign by itself neither reclassifies that H-GEVAG horizon nor identifies an inner horizon of a global NH spacetime, since the NH prescription specifies only \emph{local} data.

We shall now discuss how the results above change when we use proper areas of 2-surfaces instead of the naive simple-area prescription.

\subsection{NH-Prescription Using Proper Areas of Nearby Two-Surfaces}
\label{sec:proper}
As mentioned in the Introduction, when studying the quantum-improved Kerr spacetime, Chen \emph{et al.} \cite{Chen2022} already explicitly compared the proper area of constant-radius surfaces with the simpler replacement of the horizon radius in the Boyer--Lindquist radial coordinate. Our calculation revisits the same distinction for the local NH-GEVAG prescriptions. In a Kerr-like Boyer--Lindquist metric with radial function $\Delta(r)$, the proper area of a constant-$t$, constant-$r$ two-surface (approached from the exterior) is given by the integral
\begin{equation}
 \mathcal A(r)=2\pi\int_0^\pi \!\dd\theta\,\sin\theta\,
 \sqrt{(r^2+a^2)^2-a^2\Delta(r)\sin^2\theta}.
 \label{eq:properA}
\end{equation}
At a horizon, $\Delta(R)=0$, and one can check that this integral reduces to $\mathcal{A}(R)\equiv A_H=4\pi x$, where $x=R^2+a^2$.  Its first radial derivative, however, is
\begin{equation}
\mathcal A'(R)=8\pi R-\frac{4\pi a^2}{3x}\Delta'(R),
 \label{eq:properAprime}
\end{equation}
which contains a term involving $\Delta'(R)$.  
To see this explicitly, differentiate Eq.\eqref{eq:properA} under the integral sign.
At $r=R$, the horizon condition $\Delta(R)=0$ makes the square root in the
integrand equal to $x=R^2+a^2$, and hence
\begin{align}
 \mathcal A'(R)
 &=\frac{2\pi}{2x}\int_0^\pi\!\dd\theta\,\sin\theta
 \left[4Rx-a^2\Delta'(R)\sin^2\theta\right]\\
 &=\frac{\pi}{x}\left[2\cdot 4Rx\,
 -a^2\Delta'(R)\left(\frac43\right)\right],
\end{align}
where we have used
$\int_0^\pi\sin\theta\,\dd\theta=2$ and
$\int_0^\pi\sin^3\theta\,\dd\theta=4/3$.
This gives Eq.\eqref{eq:properAprime} directly.

Now consider a distinct NH-prescription in which the coupling is continued as $G_{\rm eff}^{(\varepsilon)}(r)=G/f'(\mathcal A(r))$, with $\mathcal A(r)$ computed from the \emph{same} local Kerr-like metric. The corresponding local radial function is $\Delta_{\rm NH}^{(\mathcal A)}(r)=r^2+a^2-2MrG/f'(\mathcal A(r))$, which differs off the horizon from the simple-area function in Eq.\eqref{eq:germ}. Define $\gamma_f\equiv f''(A_H)/f'(A_H)$ and keep $M,a$ fixed under the radial derivative. Since $2MRG_{\rm eff}(R)=x$, differentiating  $\Delta_{\rm NH}^{(\mathcal A)}(r)$ while keeping $M$ and $a$ fixed gives 
\begin{equation}
 \Delta'(R)=\frac{R^2-a^2}{R}+x\gamma_f\mathcal A'(R).
 \label{eq:properimplicit}
\end{equation}
Here and in the following proper-area calculation, $\Delta'(R)$ denotes the radial derivative of $\Delta_{\rm NH}^{(\mathcal A)}$, not that of the simple-area NH continuation. This is because, by the chain rule,
\begin{align}
 \left.\frac{\dd G_{\rm eff}^{(\varepsilon)}}{\dd r}\right|_R
 &=-G_{\rm eff}(R)\,\frac{f''(A_H)}{f'(A_H)}\mathcal A'(R)\\
 &=-G_{\rm eff}(R)\gamma_f\mathcal A'(R),
\end{align}
and thus
\begin{align}
 \Delta'(R)&=2R-2M G_{\rm eff}(R)
 -2MR\left.\frac{\dd G_{\rm eff}^{(\varepsilon)}}{\dd r}\right|_R\\
 &=2R-\frac{x}{R}+x\gamma_f\mathcal A'(R),
\end{align}
where $2MRG_{\rm eff}(R)=x$ was used in the last step.
Since $2R-x/R=(R^2-a^2)/R$, Eq.\eqref{eq:properimplicit} follows.

Combining Eqs.\eqref{eq:properAprime} and \eqref{eq:properimplicit} then yields, with
\begin{equation}
Q \equiv 1+\frac{4\pi a^2}{3}\frac{f''(A_H)}{f'(A_H)}=1+\frac{4\pi a^2}{3}\gamma_f,  \label{eq:Qdef}
\end{equation}
the expression
\begin{equation}
 \Delta'(R)=\frac{(R^2-a^2)/R+8\pi Rx\gamma_f}{Q},
 \qquad
 T_{\rm NH}^{(\mathcal A)}=\frac{T_{\rm NH}^{(A)}}{Q},
 \label{eq:Tproper}
\end{equation}
where $T_{\rm NH}^{(A)}$ denotes the simple-area temperature in Eq.\eqref{eq:TNH}.  
The Hawking temperature thus picks up an additional, overall normalization factor.
These formulas require a regular local solution with $Q\neq 0$. Note that the case $Q=0$ is singular rather than removable, as shown below.
The two off-horizon extension prescriptions generally differ, but they agree whenever $a=0$ or $f''=0$, as well as at a regular zero of the simple-area temperature. 

For our black hole entropy with logarithmic correction, $q=1+\alpha/x$ and
\begin{equation}
 Q=1-\frac{\alpha a^2}{3x(x+\alpha)}.
\end{equation}
Consequently, the temperature becomes
\begin{equation}
 T_{\rm NH}^{(\mathcal A)}=
 \frac{R^2-a^2-\alpha}{4\pi R(x+\alpha)}
 \left(1-\frac{\alpha a^2}{3x(x+\alpha)}\right)^{-1}.
 \label{eq:Tproperlog}
\end{equation}
To obtain Eq.\eqref{eq:Tproperlog}, we first consider the 
simple-area temperature in Eq.\eqref{eq:TNH} for the case of logarithmic entropy.
At the horizon, $A_H=4\pi x$,
$f'(A_H)=(x+\alpha)/x$ and
$f''(A_H)/f'(A_H)=-\alpha/[4\pi x(x+\alpha)]$.
It follows, using Eq.\eqref{eq:TH}, that
\begin{equation}
 T_{\rm NH}^{(A)}
 =\frac{R^2-a^2}{4\pi Rx}
   -\frac{\alpha R}{2\pi x(x+\alpha)}
 =\frac{R^2-a^2-\alpha}{4\pi R(x+\alpha)}.
\end{equation}
Dividing this result by $Q$ in Eq.\eqref{eq:Tproper},
and using the logarithmic $Q$ displayed just above,
gives Eq.\eqref{eq:Tproperlog}.

For positive $\alpha$ on an admissible outer horizon, $a^2/x\leqslant1/2$ and $0<\alpha/(x+\alpha)<1$, so $5/6<Q\leqslant1$, with equality at the upper bound only for $a=0$. 
For negative $\alpha$ on an admissible branch, where $q=(x+\alpha)/x>0$, $Q \geqslant 1$. 
Therefore, in this regime the proper-area continuation rescales the magnitude, but not the sign, of the simple-area signed temperature. Where two distinct admissible branches exist, they have opposite signed temperatures and the self-consistency fold remains at zero signed surface gravity when $Q$ stays regular. What happens for a general entropy correction? 

Eqs.\eqref{eq:properAprime} and \eqref{eq:properimplicit}, together with the definition of $Q$ in Eq.\eqref{eq:Qdef}, give the first derivative of the proper area as
\begin{flalign}
 \mathcal{A}'(R)
&=8\pi R-\frac{4\pi a^2}{3x}
 \left(\frac{R^2-a^2}{R}+x\gamma_f\mathcal A'(R)\right)\\
&=\frac{1}{Q}\left[8\pi R-\frac{4\pi a^2}{3(R^2+a^2)}\frac{R^2-a^2}{R}\right]\\
&=\frac{1}{Q}\left[\frac{4\pi(6R^4+5a^2R^2+a^4)}{3R(R^2+a^2)}\right].
\end{flalign}
The term in the square bracket is evidently positive. Consequently, $Q<0$ implies
$\mathcal A'(R)<0$, which means that the proper area of constant-radius surfaces initially \emph{decreases} in the outward radial direction. Although this does not by itself establish a geometrical inconsistency, such a peculiar behavior motivates restricting attention to $Q>0$ within the present prescription. Now is a good time to return to the limiting case $Q=0$ which is singular.

Indeed, the self-consistency relations imply
\begin{equation}
 Q\mathcal{A}'(R)= \frac{4\pi(6R^4+5a^2R^2+a^4)}{3R(R^2+a^2)}>0,
\end{equation}
for $R>0$. Thus, when $Q=0$, these relations admit no simultaneous solution with finite $\mathcal A'(R)$ and $\Delta'(R)$. This is not merely a removable singularity in the temperature since the numerator $T_{\rm NH}^{(A)}$ is strictly nonzero at $Q=0$.
Consequently, $Q=0$ does not correspond to a regular near-horizon solution within the present self-consistent proper-area prescription. For a general entropy function, $Q=0$ can separate the $Q>0$ and $Q<0$ sectors, such that one cannot continuously pass from one sector to the other through a family of regular solutions satisfying our equations.
This provides a stronger motivation for our earlier preference to restrict attention to $Q>0$, where the proper area initially increases outward and the temperature sign agrees with the simple-area prescription.

The first-law implication is more substantial.  Eq.\eqref{eq:firstlawNH} is an exact identity for the simple-area prescription, whereas Eq.\eqref{eq:Tproper} gives 
\begin{flalign}
 \dd M&=Q\,T_{\rm NH}^{(\mathcal A)}\dd S+\Omega_H\dd J \\
 &=T_{\rm NH}^{(\mathcal A)}\dd S+\Omega_H\dd J
 +(Q-1)T_{\rm NH}^{(\mathcal A)}\dd S.
 \label{eq:firstlawproper}
\end{flalign}
With the same $S,J,\Omega_H$, the naive two-term form
$\omega_{\mathcal A}=T_{\rm NH}^{(\mathcal A)}\dd S+\Omega_H\dd J$
is generally not closed.  Indeed, $\dd \omega_{\mathcal A} = 0$ would require the vanishing of the difference
\begin{equation}
 \left(\frac{\partial T_{\rm NH}^{(\mathcal A)}}{\partial J}\right)_S
 -\left(\frac{\partial\Omega_H}{\partial S}\right)_J
 =\left(\frac{\partial}{\partial J}
 \left[(Q^{-1}-1)T_{\rm NH}^{(A)}\right]\right)_S,
 \label{eq:nonclosureproper}
\end{equation}
but this is clearly generically nonzero.
For example, with logarithmic entropy, the leading small-$a$, small-$\alpha$ term at fixed $x$ is $G\alpha a/(3\pi x^3)$.  Hence $E=M+C$ \emph{does not follow} from a simple two-term first law with the proper-area temperature. If we want to impose $E=M+C$, we would need to introduce a different potential or a work term.

The failure of closure for the proper-area prescription demonstrates that thermodynamic integrability depends on the choice of first-order near-horizon data. Although the simple-area prescription yields an integrable first law, integrability alone does not provide a justification for the chosen area continuation. We have also not proven whether the simple-area prescription is the unique one that can give an integrable first law. Thus whether this prescription is preferred over another remains an open issue.

Before moving on to the next subsection, it is worth emphasizing that Kerr-like parametrized metrics are often used phenomenologically  to study some properties of the spacetimes without requiring that they are exact solutions to the field equations of a specific modified gravity theory \cite{Johannsen2013,CardosoPaniRico2014}. Similarly, any local NH-prescription in GEVAG is a kinematical surface-gravity ansatz, not necessarily a solution to the GEVAG field equations.

\subsection{Illustrative Comparison With a Naive Rotating EGC Continuation}\label{NaiveEGC}
The sign of the lower-branch NH-GEVAG surface gravity acquires a simple interpretation if, purely for comparison, we naively extend the entropy--geometry correspondence (EGC) radially using a Kerr-like ansatz. Of course, EGC was developed for static, spherically symmetric metrics \cite{AnandMatter,AnandOptical,AnandHolographic,JusufiAnandNonlocal}, and its extension to the rotating case has not been constructed. Still, in the spherically symmetric case, EGC essentially amounts to promoting $G$ to a radial function \cite{Ong2026}. Thus 
we \emph{formally} retain the Boyer--Lindquist Kerr structure, and set
\begin{equation}
 G_{\rm eff}^{\rm EGC}(r)=\frac{G}{f'(4\pi(r^2+a^2))},
\end{equation}
so that its horizon function is
\begin{equation}
 \Delta_{\rm EGC}(r)=r^2+a^2-2MrG_{\rm eff}^{\rm EGC}(r)
 =\frac{\mathcal F(r;M,a)}{f'(4\pi(r^2+a^2))}.
 \label{eq:EGCdelta}
\end{equation}
Similar to what we have done before in simple-area prescription, the assignment $4\pi(r^2+a^2)$ away from a horizon is not the actual area of an arbitrary constant-$r$ two-surface. This allows us to compare with NH-GEVAG results with the same prescription. However, unlike the NH-GEVAG case which by construction, only makes sense in the $\varepsilon$-neighborhood of the horizon, Eq.\eqref{eq:EGCdelta} is assumed for \emph{all} $r$ in the domain of this illustrative metric. Provided $f'>0$ and regular there, the roots of $\mathcal F$ are now roots of \emph{one} radial metric function. Its signed surface-gravity temperature at a simple root is 
\begin{align}
 T^{\rm signed}_{\rm EGC}(R)&=\frac{\Delta'_{\rm EGC}(R)}{4\pi(R^2+a^2)}
 =\frac{\partial_R\mathcal F(R;M,a)}{4\pi(R^2+a^2)f'(A_H)}\\
 &=T^{\rm signed}_{\rm NH}(R).
 \label{eq:EGCTNH}
\end{align}
This equality follows from sharing the \emph{simple-area local derivative} in Eq.\eqref{eq:germ}. This result need not extend automatically to the proper-area continuation in Sec.\eqref{sec:proper}.

For logarithmic entropy, the radial function factorizes nicely and we have
\begin{equation}
 \Delta_{\rm EGC}(r)=
 \frac{(r^2+a^2)\bigl(r^2-2mr+a^2+\alpha\bigr)}{r^2+a^2+\alpha}.
 \label{eq:EGClog}
\end{equation}
This expression reduces to the standard GR one when $\alpha=0$, i.e, when the logarithmic correction is absent.
For $\alpha>0$, $a>0$, and $m^2>a^2+\alpha$, the denominator is regular and the two positive radii $R_{\rm u,l}=m\pm\sqrt{m^2-a^2-\alpha}$ are respectively the outer and inner roots of this \emph{single} illustrative EGC geometry. Their signed temperatures are positive and negative, respectively, exactly as in Eq.\eqref{eq:TNHlog}. Unlike a fixed-coupling H-GEVAG metric, it makes sense to ask what is the asymptotic value of $G_{\rm eff}^{\rm EGC}(r)$. This is not always well-behaved, or even well-defined, for a generic generalized entropy \cite{Ong2026}. However, 
for the logarithmic entropy, the effective coupling has the asymptotic expansion
\begin{align}
 G_{\rm eff}^{\rm EGC}(r)
 &=G\frac{r^2+a^2}{r^2+a^2+\alpha}\\
 &=G\left[
 1-\frac{\alpha}{r^2}+\frac{\alpha(a^2+\alpha)}{r^4}+O(r^{-6})
 \right].
\end{align}
Thus $G_{\rm eff}^{\rm EGC}(r)\to G$ as
$r\to\infty$, with the leading correction
decaying as $r^{-2}$. It should be emphasized again that this asymptotic behavior belongs exclusively to the illustrative naive global EGC continuation only; neither H-GEVAG nor the local NH-GEVAG prescription invokes such a radial limit.

At the algebraic fold $m^2=a^2+\alpha$, the EGC radial function has a double root and its signed surface gravity vanishes. Approaching that fold from within the H-GEVAG two-geometry region, two distinct constant-coupling outer-horizon geometries coalesce into one \emph{nonextremal} fixed-metric Kerr black hole. Thus the naive EGC completion supplies a concrete possible \emph{global interpretation} for the signs of the surface gravity (equivalently, temperature) obtained in NH-GEVAG framework. In the illustrative global EGC completion, the negative signed surface gravity belongs to the inner root of a single metric. By contrast, the local NH-GEVAG derivative by itself does not determine the global horizon classification. Moreover, the same algebraic radius may still be the outer horizon of a separate H-GEVAG Kerr metric. No identification between a lower candidate horizon in NH-GEVAG and an EGC inner horizon is implied in general.

\section{Temperature and Specific Heat}
The logarithmic generalized entropy reads
\begin{equation}
 S(R,a)=\frac\pi G\left[R^2+a^2+\alpha\ln\left(\frac{4\pi(R^2+a^2)}G\right)\right].
 \label{eq:entropylog}
\end{equation}
For two distinct admissible H-GEVAG geometries at the same $(M,a,\alpha)$ with $\alpha>0$, Eq.\eqref{eq:roots} gives $R_{\rm u}>R_{\rm l}>0$ and hence $A_{\rm u}>A_{\rm l}$. At fixed $a$ and $\alpha$, Eq.~\eqref{eq:entropylog} gives
\[
 \left(\frac{\partial S}{\partial R}\right)_{a,\alpha}
 =\frac{2\pi R}{G}f'(A_H)
 =\frac{2\pi R}{G}\left(1+\frac{\alpha}{R^2+a^2}\right)>0.
\]
Thus $S_{\rm u}>S_{\rm l}$.
In this section we will restrict the discussion to the $\alpha>0$ case, reserving the $\alpha < 0$ case for the next section.

The temperature comparison is more surprising. 
Recall that with $m\equiv GM$, the upper and lower horizon radii are 
\begin{equation}
R_{\rm u,l}=m\pm\delta,\qquad
\delta\equiv \sqrt{m^2-a^2-\alpha},
\end{equation}
and the Hawking temperature of a given $R$ is 
\begin{equation}
T_{\rm H}(R)=\frac{R^2-a^2}{4\pi R(R^2+a^2)}.
\end{equation}
The difference between the two temperatures, after some simplification, is found to be
\begin{equation}
T_{\rm H,u}-T_{\rm H,l} = \frac{\delta}{2\pi}\left[\frac{4m^2a^2-2a^2\alpha -\alpha^2}{(a^2+\alpha)(4m^2a^2+\alpha^2)}\right].
\end{equation}
Within the admissible two-geometry region, the denominator is positive and $\delta>0$. Thus the ordering is determined entirely by the expression in the numerator: 
$4m^2a^2-2a^2\alpha-\alpha^2$. The smaller black hole is colder when this expression is positive and hotter when it is negative.

For example, with $G=m=1$, at $a=0.6$ and $\alpha=0.55$ the two radii are $R_{\rm u}=1.3$, $R_{\rm l}=0.7$, and the temperatures are
\begin{equation}
 T_{\rm H,u}=0.03971> T_{\rm H,l}=0.01739.
 \label{eq:coldsmall}
\end{equation}
The smaller H-GEVAG black hole is colder. At parameter values $a=0.1,\alpha=0.7$, the smaller branch is instead the hotter one. 

A natural question to ask is: when does the temperature ordering reverse? We use the previously defined dimensionless parameters $\chi$ and $\bar\alpha$. Setting $T_{\rm H,u}=T_{\rm H,l}$ away from the fold then gives
\begin{equation}
4\chi^2-2\chi^2 \bar\alpha-\bar\alpha^2=0,
\end{equation}
and hence the temperature-equality curve is
\begin{equation}
\bar\alpha_*(\chi)=\chi\sqrt{\chi^2+4}-\chi^2.
\end{equation}
For a given spin $0<\chi<1$, the two-geometry region is
\begin{equation}
2\chi(1-\chi)\leqslant \bar\alpha<1-\chi^2.
\end{equation}
The equality curve lies strictly above the geometric-extremality edge for $\chi>0$, since $\bar\alpha_*-2\chi(1-\chi)=\chi(\sqrt{\chi^2+4}+\chi-2)>0$. To lie within the two-geometry region, it must also obey $\bar\alpha_*(\chi)<1-\chi^2$. At the critical point,
\begin{equation}
\chi\sqrt{\chi^2+4}=1 \Longrightarrow \chi_c=\sqrt{\sqrt{5}-2}\approx 0.485868.
\label{crit}
\end{equation}
This value is somewhat special as will be discussed soon.

For comparison, Faizal and Khalil calculated a corrected Kerr temperature and fixed-$J$ heat capacity from a GUP entropy--area relation whose large-area expansion includes a logarithmic term \cite{FaizalKhalil2015}. Their calculation employs the ordinary Kerr horizon relation and the full GUP entropy function, rather than the horizon-dependent gravitational coupling and GEVAG-geometries considered here.

One may compute the formal fixed-$J$ H-GEVAG thermal response, i.e., the specific heat\footnote{Due to the non-integrability of the first law, this is not the same as $\left(\frac{\partial M}{\partial T_{\rm H}}\right)_J$.}
\begin{flalign}
 C_J^{(\rm H)}&:=T_{\rm H}\left(\frac{\partial S}{\partial T_{\rm H}}\right)_J\\
 &=-\frac{2\pi(R^2-a^2)(R^2+a^2+\alpha)^2}{G\left[R^4+(\alpha-6a^2)R^2-\alpha a^2-3a^4\right]},
 \label{eq:CJ}
\end{flalign}
with $J=Ma$ and $M$ given by Eq.\eqref{eq:massstate}. Its divergences and sign changes may be useful for some diagnostics, but Eq.\eqref{eq:nonclosed} means they should \emph{not} be presented as definitive H-GEVAG equilibrium stability boundaries. Even for the ordinary Kerr black hole, the heat capacity is not an ensemble-independent stability criterion \cite{Avramov2024}.

At the self-consistency fold, 
\begin{equation}
R=m,\qquad \alpha=m^2-a^2.
\end{equation}
the specific heat reduces to 
\begin{equation}
 C_{J,\rm fold}^{(\rm H)} = -\frac{4\pi m^2}{G}\left(\frac{1-\chi^2}{1-4\chi^2-\chi^4}\right).
\end{equation}
This quantity diverges when $1-4\chi^2-\chi^4=0$, i.e., when
\begin{equation}
\chi_c=\frac{a_c}{m}=\sqrt{\sqrt{5}-2}=\varphi^{-3/2}, 
\label{eq:golden}
\end{equation}
where 
\begin{equation}
 \tcbhighmath[fuzzy halo=1mm with goldenpoppy!50!white,arc=1pt,
  boxrule=0pt,frame hidden]{\varphi=\frac{1+\sqrt5}{2}}
\end{equation}
is the golden ratio\footnote{Curiously, the reciprocal value $G_{\rm eff}/G
=\varphi$ was previously encountered in the Schwarzschild
case of H-GEVAG for a particular negative logarithmic
correction; see footnote 7 of Ref.~\cite{2505.07972}.
Here, we obtain instead $G_{\rm eff}/G=\varphi^{-1}$
at the critical point with a positive logarithmic correction.
We attach no particular physical significance to this
observation.}.
The geometric mass parameter at that point is $\mu_c/m=(1+\chi_c^2)/2=\varphi^{-1}$, so $(a_c/\mu_c)^2=\varphi^{-1}$. The specific heat diverges at the same point where the temperature ordering switches in Eq.(\ref{crit}). This value therefore marks the point where the local slope of the temperature profile at the branch merger changes sign.

The golden-ratio value has occurred in the historical Kerr heat-capacity discussion, in which the distinction between holding $J$ fixed and holding $a=J/M$ fixed is crucial \cite{Baez2013}. The transition from negative to positive specific heat occurs when $J/(GM^2) = \varphi^{-1/2}$ when $a$ is held fixed \cite{davies2}, which is arguably not very physical. Holding $J$ fixed would instead give the critical value as $J/(GM^2) = \sqrt{2\sqrt{3}-3}$ \cite{davies}. In our case, however, the golden ratio occurs while Eq.(\ref{eq:CJ}) \emph{is} fixing $J$. In fact, there is a deeper reason here. 

We note that at fixed $a$,
\begin{equation}
\frac{\partial T_{\rm H}}{\partial R}=\frac{-R^4+4a^2R^2+a^4}{4\pi R^2(R^2+a^2)^2},
\end{equation}
so that at the fold $R=m$ and the derivative vanishes when $-m^4+4a^2m^2+a^4=0$, exactly when $\chi=\varphi^{-3/2}$. This suggests that the divergence of the fixed-$J$ thermal response at the fold is governed by the fixed-$a$ temperature-stationarity condition, as we now show. The reason this happens is because, for logarithmic entropy,
\begin{equation}
M(R,a)=\frac{R^2+a^2+\alpha}{2GR}, 
\end{equation}
and thus
\begin{equation}
\left(\frac{\partial M}{\partial R}\right)_a =\frac{R^2-a^2-\alpha}{2GR^2}.
\end{equation}
This partial derivative vanishes at the fold, at which 
\begin{equation}
R=m=GM,\qquad \alpha = m^2 - a^2.
\end{equation}
On the other hand, $J=Ma$, and thus its differential is
\begin{flalign}
\dd J &= a~\dd M + M \dd a \\
&= a\left[\left(\frac{\partial M}{\partial R}\right)_a \dd R + \left(\frac{\partial M}{\partial a}\right)_R \dd a\right]+ M \dd a\\
&= a\left(\frac{\partial M}{\partial R}\right)_a \dd R +\left[
M+a\left(\frac{\partial M}{\partial a}\right)_R
\right] \dd a. \label{varJ}
\end{flalign}

For fixed-$J$ variation, $\dd J =0$. Along a constant-$J$ curve, $a$ becomes a function of $R$ only, and thus $\dd a = (\dd a/ \dd R)_J \dd R$, which allows us to obtain from Eq.(\ref{varJ}) above,
\begin{flalign}
\left(\frac{\dd a}{\dd R}\right)_J
&= -\left(\frac{\partial M}{\partial R}\right)_a\left[\frac{a}{M+a\left(\frac{\partial M}{\partial a}\right)_R}\right]\\
&=-\frac{a(R^2-a^2-\alpha)}
{R(R^2+3a^2+\alpha)}.
\end{flalign}
At the fold, the numerator vanishes, but the denominator remains positive because
\begin{equation}
\left.
\left[
M+a\left(\frac{\partial M}{\partial a}\right)_R
\right]\right|_{\rm fold}
=\frac{m^2+a^2}{Gm}>0.
\end{equation}
Therefore
\begin{equation}
\left(\frac{\dd a}{\dd R}\right)_J =-\frac{a(\partial M/\partial R)_a}{M+a(\partial M/\partial a)_R}=0
\end{equation}
at the fold.

The H-GEVAG temperature differential is 
\begin{equation}
\dd T_{\rm H}
=\left(\frac{\partial T_{\rm H}}{\partial R}\right)_a \dd R
+\left(\frac{\partial T_{\rm H}}{\partial a}\right)_R \dd a.
\end{equation}
Along a constant-$J$ curve, we thus have
\begin{equation}
\left(\frac{\dd  T_{\rm H}}{\dd R}\right)_J=\left(\frac{\partial T_{\rm H}}{\partial R}\right)_a + \left(\frac{\partial T_{\rm H}}{\partial a}\right)_R \left(\frac{\dd a}{\dd R}\right)_J,
\label{diffe}
\end{equation}
where
\begin{equation}
\left(\frac{\partial T_{\rm H}}{\partial R}\right)_a
=\frac{-R^4+4a^2R^2+a^4}{4\pi R^2(R^2+a^2)^2},
\end{equation}
and 
\begin{equation}
\left(\frac{\partial T_{\rm H}}{\partial a}\right)_R
=-\frac{aR}{\pi(R^2+a^2)^2}.
\end{equation}
At the fold, as we just proved, $(\dd a/\dd R)_J=0$, and so the entire second term in Eq.(\ref{diffe}) vanishes and we have
\begin{equation}
\left(\frac{\dd  T_{\rm H}}{\dd R}\right)_J=\left(\frac{\partial T_{\rm H}}{\partial R}\right)_a.
\label{fixedJa}
\end{equation} 
In other words, the fixed-$J$ and fixed-$a$ curves are tangent at the fold. 

\begin{figure}[t]
\centering\includegraphics[width=1.00\linewidth]{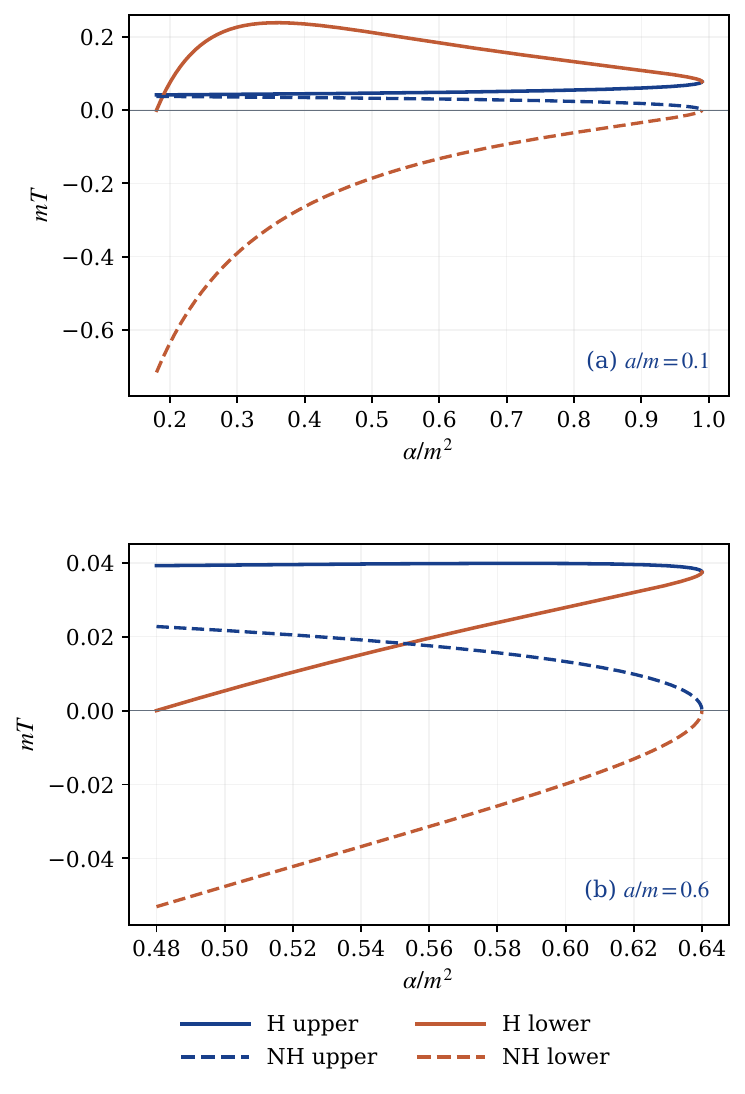}
\caption{Temperature profiles plotted over the interval supporting two admissible H-GEVAG outer-horizon geometries, at fixed dimensionless spins $\chi=0.1$ and $\chi=0.6$, respectively. Solid lines are H-GEVAG Hawking temperatures; dashed lines give the signed NH-GEVAG local surface-gravity temperatures, assuming the simple-area prescription. Negative values for NH-GEVAG temperature are not assigned a thermal equilibrium interpretation, in fact their physical interpretation remains unresolved.}\label{fig:temps}
\end{figure}

Of course we are not claiming that the golden ratio has any physical relevance, but it is still mathematically interesting to see its return in the H-GEVAG-Kerr black hole with logarithmic correction. Strictly speaking, the appearance of the golden ratio here is not an
independent coincidence from the usual Kerr case in GR. Recall that, for an ordinary
Kerr black hole, under variations at fixed $a=J/M$, when $(a/\mu)^2=\varphi^{-1}$ the temperature becomes stationary\footnote{The same golden-ratio condition appears in the effective spring-constant description of ordinary Kerr black holes in Ref.\cite{GoodOng2015}. With $k=\mu\Omega_H^2$ and $k_*=k/\kappa_0$, where $\kappa_0=1/(4\mu)$ is the Schwarzschild surface gravity at the same geometric mass, one has $k_*=a^2/R^2$. The fixed-$a$ temperature-stationarity condition is $k_*=\sqrt5-2=\varphi^{-3}$, equivalent to $(a/\mu)^2=\varphi^{-1}$.}. At the H-GEVAG self-consistency fold, $R=m=GM$, the effective Kerr mass parameter satisfies
\begin{equation}
 \mu=\frac{m^2+a^2}{2m}.
\end{equation}
Evaluating this at $\chi_c=\sqrt{\sqrt{5}-2}$,
we find
\begin{equation}
 \frac{\mu_c}{m}
 =\frac{1+\chi_c^2}{2}
 =\varphi^{-1},
 \qquad
 \left(\frac{a_c}{\mu_c}\right)^2
 =\varphi^{-1}.
\end{equation}
Thus, the critical fold geometry satisfies precisely the ordinary Kerr fixed-$a$ temperature-stationarity condition. 
The golden-ratio critical spin therefore marks the intersection of the self-consistency fold with the familiar Kerr temperature-stationarity locus. It does not
signal a new genuine thermodynamic phase transition.

What happened in the NH-GEVAG case? 
Consider the simple-area prescription first. 
For logarithmic entropy, again with $m=GM$, the NH-GEVAG temperature is
\begin{equation}
T_{\rm NH}^{(A)}
=\frac{R^2-a^2-\alpha}
{4\pi R(R^2+a^2+\alpha)}
=\frac{R-m}{4\pi mR}.
\end{equation}
The two self-consistent radii are 
\begin{equation}
R_{\rm u,l}=m\pm\delta,\qquad
\delta=\sqrt{m^2-a^2-\alpha}.
\end{equation}

The temperatures of the upper and lower branches are, respectively, given by
\begin{equation}
 T_{\rm NH}^{(A)}(R_{\rm u,l}) =\pm \frac{\delta}{4\pi m (m\pm\delta)},
\end{equation}
so the lower branch has negative signed surface-gravity temperature. There is no temperature-ordering reversal analogous to the H-GEVAG case. The two signed temperatures coincide only at the fold, where both vanish. Because NH-GEVAG cannot determine the global structure of the geometry, one cannot conclude based on this alone that the lower branch is an inner horizon. As it turns out, calculations like the above, \emph{mutatis mutandis}, show that Eq.(\ref{fixedJa}) still holds. However, 
writing the temperature as 
\begin{equation}
T_{\rm NH}^{(A)}=\frac{N(R)}{D(R)},
\end{equation}
where the numerator and denominator are, respectively,
\begin{equation}
N(R)\equiv R^2-a^2-\alpha,\quad
D(R)\equiv 4\pi R(R^2+a^2+\alpha);
\end{equation}
and using the fact that $N(m)=0$ at the fold,
one would find that at the fold,
\begin{equation}
\begin{aligned}
\left.
\left(\frac{\partial T_{\rm NH}^{(A)}}{\partial R}\right)_a
\right|_{\rm fold}
&=\left.\frac{N'(R)}{D(R)}\right|_{R=m}\\
&=\frac{2m}{4\pi m(2m^2)}\\
&=\frac{1}{4\pi m^2}>0.
\end{aligned}
\end{equation}
Interestingly, at a specified fold mass $m$, this result has no additional dependence on $J$, $a$ or $\alpha$. One can check that the result is consistent with the case of logarithmic NH-GEVAG Schwarzschild. The simple-area NH prescription gives a universal temperature slope at the fold, and rotation does not modify it, even though rotation profoundly changes the H-GEVAG temperature behavior.

Since $\left.\left(\frac{\partial T_{\rm NH}^{(A)}}{\partial R}\right)_a
\right|_{\rm fold}$ never vanishes, there is no special value at which the NH-GEVAG temperature becomes stationary at the fold.  Note that the quantity $(4\pi m^2)^{-1}$ is the local temperature slope at the fold, not the specific heat. In fact, $C_J^{(\rm NH,A)}=T_{\rm NH}^{(A)}(\partial S/\partial T_{\rm NH}^{(A)})_J$ vanishes there because the signed temperature is zero and the fixed-$J$ derivative is finite. There is no special golden-ratio critical spin. Under a regular proper-area prescription ($Q>0$), the fold remains at zero signed surface gravity, with temperature slope $(4\pi m^2Q_{\rm fold})^{-1}$ along either tangent direction, where $Q_{\rm fold}$ is the value of $Q$ at the fold.

Some representative branch-temperature profiles for both H-GEVAG and NH-GEVAG (simple-area prescription) are displayed in Fig.\eqref{fig:temps}. 

\begin{figure}[t]
\centering\includegraphics[width=1.00\linewidth]{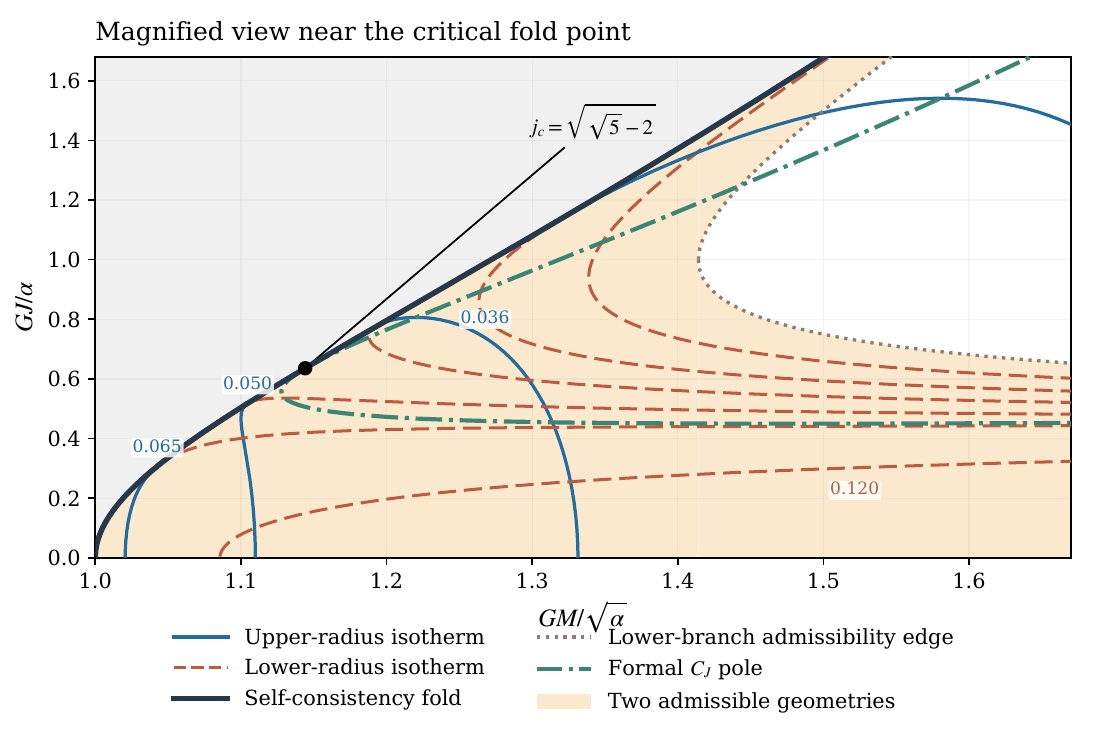}
\caption{This plot shows the parametric H-GEVAG Kerr isotherms, for fixed logarithmic entropy correction parameter $\alpha$. The vertical and horizontal axes are $Y=GJ/\alpha$ and $X=GM/\sqrt{\alpha}$, respectively.
The blue solid curves correspond to the larger-radius branch, while the orange dashed curves correspond to the smaller-radius branch. Green dash-dotted curve shows the formal $C_J$ divergence. The dark solid curve is the self-consistency fold. The black point marks the critical spin $a/(GM)=\sqrt{\sqrt5-2}$. The formal $C_J$ pole meets the fold at the critical spin.}\label{fig:Hiso}
\end{figure}
\begin{figure}[t]
\centering\includegraphics[width=1.00\linewidth]{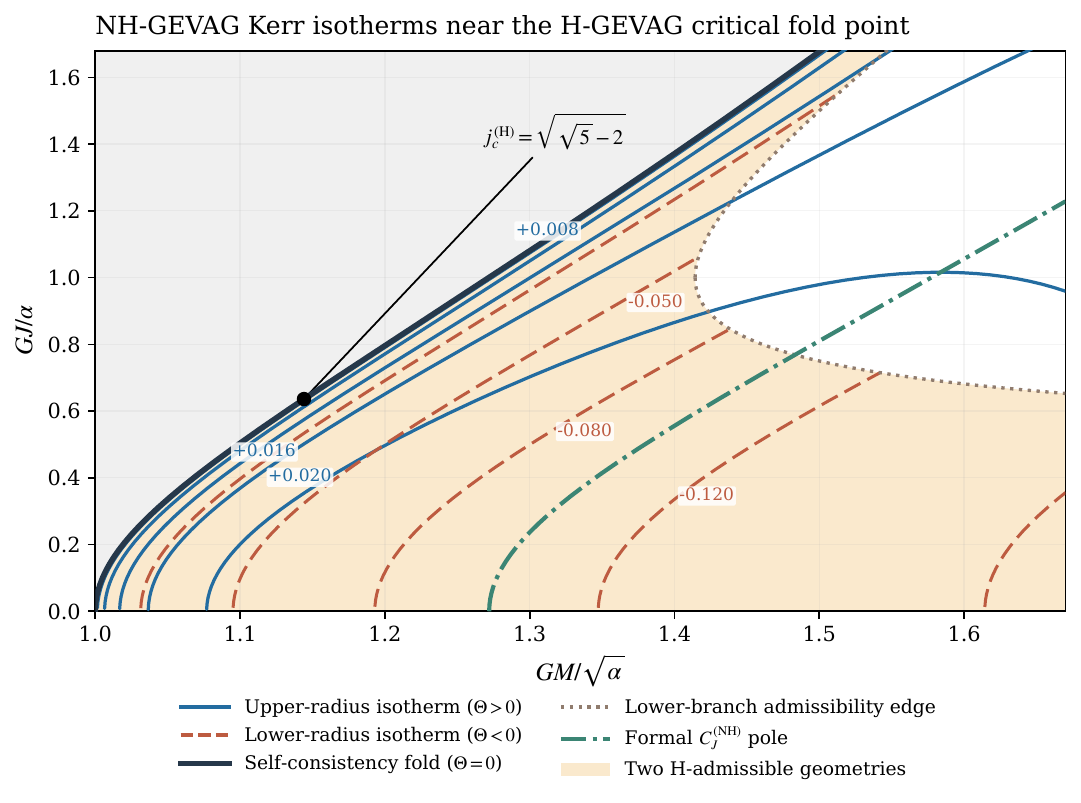}
\caption{This plot shows the parametric NH-GEVAG Kerr isotherms, for fixed logarithmic entropy correction parameter $\alpha$, and for the simple-area prescription for the off-horizon extension. The legend scheme follows that of Fig.\eqref{fig:Hiso}. The fold is now a zero-temperature boundary, where both NH-GEVAG temperatures vanish, whereas the H-GEVAG fold generally has nonzero temperature. The formal $C_J$ pole has also moved, and the green dash-dotted curve no longer intersects the fold at the H-GEVAG critical spin $\chi_c=\sqrt{\sqrt5-2}$; the point is retained here for comparison only. }\label{fig:NHiso}
\end{figure}

Meanwhile, in Fig.\eqref{fig:Hiso} and Fig.\eqref{fig:NHiso}, we show the isoterms for H-GEVAG and NH-GEVAG, respectively.
To obtain Fig.\eqref{fig:Hiso}, we have defined, for a fixed logarithmic correction $\alpha>0$, a few re-scaled variables:
\begin{equation}
s\equiv\frac{R}{\sqrt{\alpha}},\quad
b\equiv\frac{a}{\sqrt{\alpha}},\quad
\Theta\equiv\sqrt{\alpha}\,T_{\rm H}.
\end{equation}
From the temperature expression
\begin{equation}
T_{\rm H}=\frac{R^2-a^2}{4\pi R(R^2+a^2)},
\end{equation}
we can then solve for $b^2$ at a fixed temperature (equivalently, fixed $\Theta$), which gives
\begin{equation}
b^2 = s^2\left(\frac{1-4\pi \Theta s}{1+4\pi \Theta s}\right).
\end{equation}
The parametric coordinates that we use for the axes of the plot are
\begin{equation}
X\equiv\frac{GM}{\sqrt{\alpha}}=\frac{s^2+b^2+1}{2s}, ~~Y\equiv\frac{GJ}{\alpha}=Xb.
\end{equation}
We then vary $s$ while holding the rescaled temperature $\Theta$ constant to obtain the isoterms. The conditions $s>X$ and $s<X$ identify the upper and lower branches, respectively, and $s=X$ is their common fold. In both cases we require $b^2\geqslant0$ and $s\geqslant b$. For the simple-area NH isotherms, with $\Theta=\sqrt{\alpha}\,T_{\rm NH}^{(A)}$, solving $\Theta=(s-X)/(4\pi Xs)$ gives $X=s/(1+4\pi\Theta s)$ and $b^2=2sX-s^2-1$, with $X>0$.

For the positive logarithmic correction considered in these plots, the upper-radius solution is automatically an admissible outer horizon whenever the self-consistency roots are real, since $R_{\rm u}\geqslant m>a$. Thus, its admissible domain has no additional boundary beyond the self-consistency fold. By contrast, the lower-radius solution need not satisfy the outer-horizon condition $R_{\rm l}\geqslant a$. Its admissibility boundary is determined by $R_{\rm l}=a$, corresponding to geometric extremality, or equivalently $\alpha=2a(m-a)$. This explains why the contour diagrams display a separate lower-branch admissibility edge but no corresponding upper-branch edge. 
This is indeed one of the main messages of this work: \emph{the self-consistency fold and geometric extremality are different conditions}. The upper branch can terminate at the fold without becoming geometrically extremal, whereas the lower branch can cease to be admissible by crossing the geometric-extremality boundary.

\section{Negative Logarithmic Corrections}\label{sec:negalpha}
So far, we have focused on the thermodynamic properties in the $\alpha>0$ case. The $\alpha < 0$ sector has a simpler H-GEVAG branch structure, but rather different thermodynamic behaviors. In this section we take $m=GM>0$ and $a\geqslant0$, as above. From Eq.(\ref{eq:roots}), we see that for $\alpha<0$, the lower algebraic root is either nonpositive or satisfies $R_{\rm l}<a$, whereas the upper root is an admissible outer horizon precisely when
\begin{equation}
 \alpha\leqslant2a(m-a).
 \label{eq:negadmiss}
\end{equation}
This restriction is automatically satisfied for $0\leqslant a\leqslant m$ when $\alpha<0$; for $a>m$, it yields the extended geometric-extremality limit
\begin{equation}
 0\leqslant a\leqslant a_{\max}
 :=\frac{m+\sqrt{m^2-2\alpha}}{2}.
 \label{eq:negamax}
\end{equation}
Note that $a_{\max} > m$ since $\alpha < 0$. As a consequence, the admissible spin range extends beyond the standard GR-Kerr bound $a\leqslant m$.
For parameters satisfying Eq.~\eqref{eq:negadmiss}, there is exactly one admissible H-GEVAG outer-horizon geometry; outside that domain there is none. This does not
violate the ordinary Kerr bound for each individual geometry because $\mu=G_{\rm eff}M>m$ and $a\leqslant\mu$ still hold. The
algebraic fold $R=m$, when present at negative $\alpha$, satisfies $a>m$ and therefore does not correspond to an admissible outer horizon.

Rotating black holes with a scale-dependent Newton coupling have also been found to admit spin parameters beyond the usual Kerr bound under thermodynamic-consistency constraints \cite{ChenChenOhta2026}. Nevertheless, the coupling prescription and spacetime construction in that work differ from our horizon-fixed H-GEVAG geometries.

The sign of the NH temperature correction now reverses. On the self-consistent upper branch, the simple-area prescription gives, since $\alpha <0$, 
\begin{equation}
 T_{\rm NH}^{(A)}-T_{\rm H} =-\frac{\alpha}{4\pi m(R^2+a^2)}>0.
 \label{eq:negTdiff}
\end{equation}
Both temperatures are positive away from geometric extremality, although $T_{\rm H}=0$ at $R=a$ while $T_{\rm NH}^{(A)}$ need not
vanish there. Moreover, the proper-area rescaling factor obeys $Q>1$ for $\alpha<0$ and $a\neq0$ (and $Q=1$ for $a=0$). Thus its signed temperature remains positive and, for nonzero spin, is smaller than the simple-area NH value. While $T_{\rm NH}^{(A)}=(R-m)/(4\pi mR)$ increases as $\alpha$ decreases at fixed $(m,a)$, the H-GEVAG temperature is not always monotonic. Indeed, at fixed $a$, the temperature $T_{\rm H}$ is maximal when
\begin{equation}
 R^2=(2+\sqrt5)a^2.
 \label{eq:negTmax}
\end{equation}
Interestingly, the factor $2+\sqrt{5}$ is related to the golden-ratio structure encountered in the positive-$\alpha$ analysis. Since $(2+\sqrt{5})^{-1}=\sqrt{5}-2$, Eq.\eqref{eq:negTmax} is equivalent to $a/R=\varphi^{-3/2}$. Using $\mu=(R^2+a^2)/(2R)$, this further implies $a/\mu=\varphi^{-1/2}$. The same condition $a/R=\varphi^{-3/2}$ arises at the positive-$\alpha$ self-consistency fold where the formal fixed-$J$ heat-capacity pole meets the fold. Indeed, at the fold, $(\partial M/\partial R)_a=0$, so a fixed-$J$ variation is locally also a fixed-$a$ variation. 

Therefore, the two golden-ratio appearances reflect the same underlying Kerr temperature-stationarity condition instead of independent coincidences. For the negative $\alpha$ case, the temperature maximum lies strictly within the admissible sector when $\chi>\varphi^{-1/2}\approx0.786151$, with $\bar\alpha_{\rm max}=2\varphi^{3/2}\chi(1-\sqrt{\varphi}\chi)$. At the critical nominal spin $\chi=\varphi^{-1/2}$, the temperature maximum occurs precisely at $\alpha=0$, i.e., in the GR limit\footnote{Note that $\chi=\widetilde{\chi}$ because $\mu=m$ in the GR limit.}.
For $0\leqslant\chi\leqslant\varphi^{-1/2}$, $T_{\rm H}$ decreases monotonically as $\alpha$ becomes more negative.

\begin{figure}[t]
\centering
\includegraphics[width=1.0\linewidth]{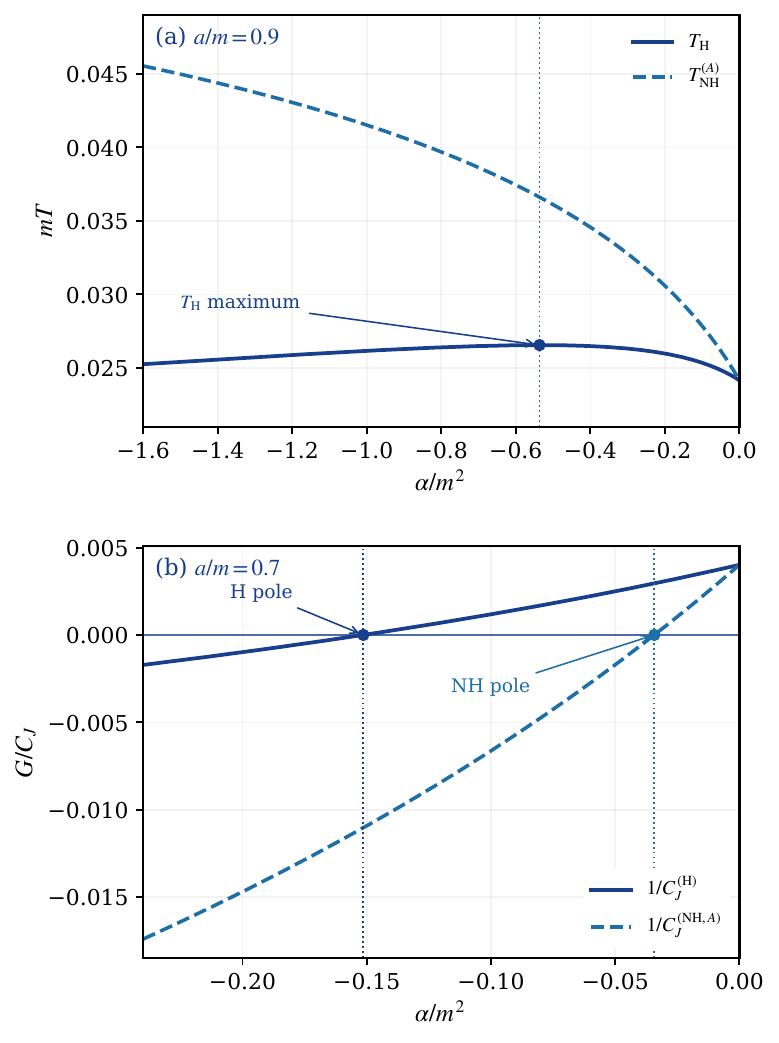}
\caption{Negative-$\alpha$ behaviour in the logarithmic model. (a) At fixed $\chi=0.9$, the H-GEVAG Hawking temperature
has a maximum at $\bar\alpha\simeq-0.53651$, while the simple-area
NH temperature rises monotonically as $\bar\alpha$ decreases.
(b) At fixed $\chi=0.7$, zeros of 
$1/C_J$ mark distinct heat-capacity poles: $\bar\alpha\simeq-0.15139$
for H-GEVAG and $\bar\alpha\simeq-0.03425$ for simple-area NH-GEVAG.
}
\label{fig:negativealpha}
\end{figure}

The formal fixed-$J$ specific heat also distinguishes the two prescriptions. Using the mass relation in Eq.(\ref{eq:massstate}),
the H-GEVAG pole condition in Eq.(\ref{eq:CJ}) is equivalent to $D_{\rm H}=0$, while direct differentiation of the simple-area NH
temperature gives
\begin{align}
 D_{\rm H}&=mR^3-3a^2R^2-ma^2R-a^4,\nonumber\\
 C_J^{(\rm NH,A)}&=-\frac{4\pi m^2R^2}{G}\,
 \frac{R-m}{D_{\rm NH}},\nonumber\\
 D_{\rm NH}&=R^3-mR^2-m^2R-ma^2.
 \label{eq:negCJ}
\end{align}
Here $\alpha$ is fixed in taking each $J$-derivative. 
As expected, the two pole conditions $D_{\rm H}=0$ and $D_{\rm NH}=0$ generally differ. For example, at $G=m=1$ and $a=0.7$ the poles occur at
$\alpha\simeq-0.15139$ and $-0.03425$, respectively. Between these values, $C_J^{(\rm H)}>0$ whereas $C_J^{(\rm NH,A)}<0$. Fig.\eqref{fig:negativealpha} illustrates both the temperature turnover and the distinct fixed-$J$ poles.

\begin{figure}[t]
\centering
\includegraphics[width=1.00\linewidth]{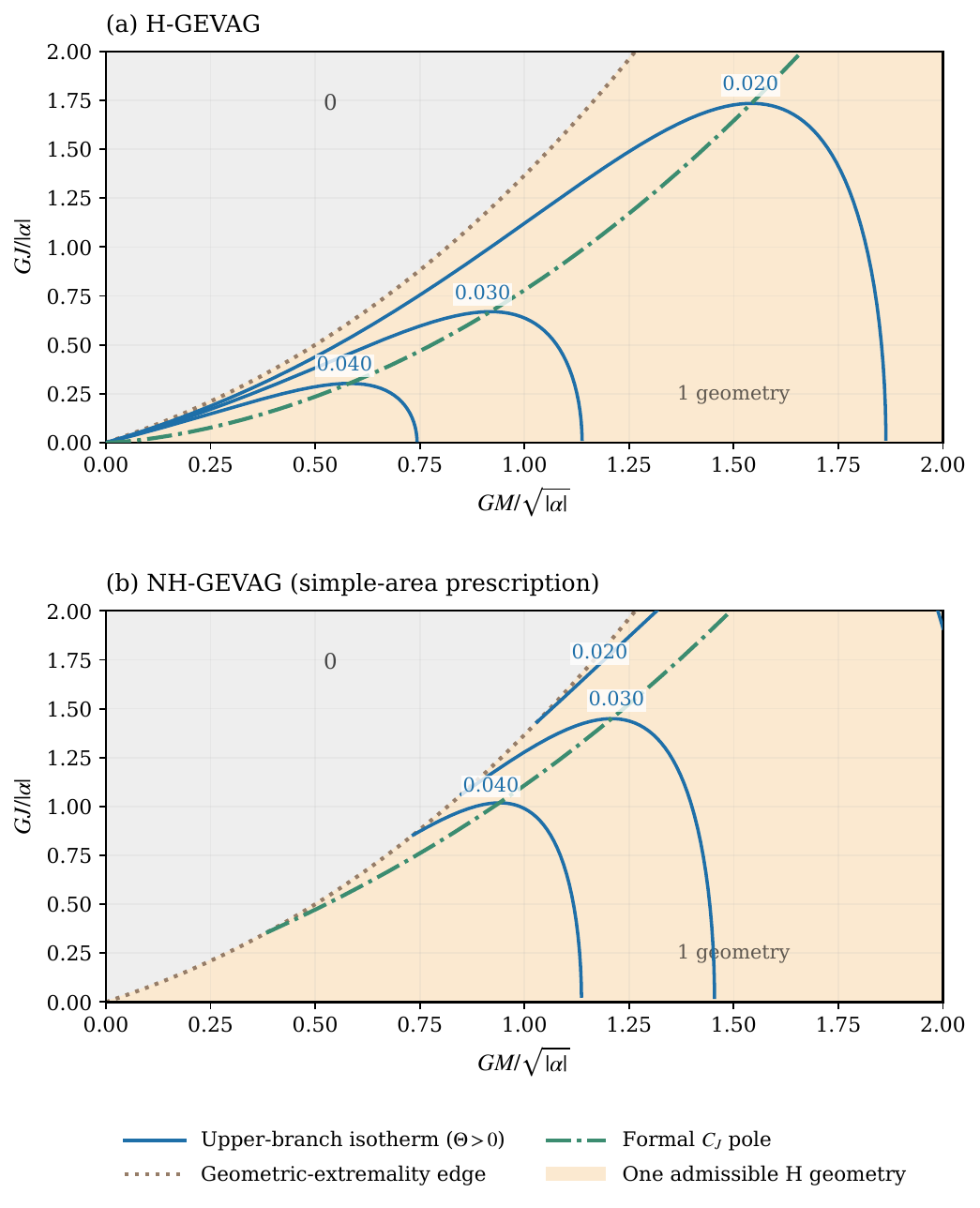}
\caption{Representative negative-$\alpha$ isotherms in the rescaled variables
$X=GM/\sqrt{|\alpha|}$ and $Y=GJ/|\alpha|$. The blue curves show the
rescaled temperatures $\Theta=\sqrt{|\alpha|}\,T=0.020,0.030,0.040$;
from left to right the values decrease. The dotted brown curve is the
geometric-extremality (outer-horizon admissibility) edge, while the
green dash-dotted curve marks the formal fixed-$J$ heat-capacity pole.
All blue isotherms are truncated at the admissibility edge. Top plot corresponds to H-GEVAG, while
bottom plot corresponds to NH-GEVAG with the simple-area prescription. Unlike
Fig.\eqref{fig:Hiso} and Fig.\eqref{fig:NHiso}, only a single admissible
branch appears, and there is no physical self-consistency fold in the
negative-$\alpha$ domain.}
\label{fig:negiso}
\end{figure}

For comparison with Fig.\eqref{fig:Hiso} and Fig.\eqref{fig:NHiso}, it is also useful to display the corresponding negative-$\alpha$
isotherms. Using the same rescaled axes $X\equiv GM/\sqrt{|\alpha|}$ and $Y\equiv GJ/|\alpha|$, one finds only a
single admissible upper branch. Fig.\eqref{fig:negiso} shows representative H-GEVAG and simple-area NH-GEVAG isotherms, together
with the geometric-extremality edge $R=a$ and the corresponding formal $C_J$ pole in each case.

As in the positive-$\alpha$ case, these are just a formal thermal response diagnostics, which should not be treated as ensemble-independent equilibrium stability boundaries. Furthermore, large $|\alpha|/m^2$ should be understood as a formal exploration of the logarithmic ansatz, instead of a carefully controlled leading-order entropy correction, for which higher order correction terms may be required.

\section{Discussion: Multiple Geometries, Different Thermodynamics}
A horizon-dependent coupling held constant throughout each fixed spacetime (as in GEVAG) is not equivalent to a radially running bulk coupling (as in EGC). 
The distinctions have been discussed in length in the Discourse \cite{Ong2026}, but in that work only the Schwarzschild-like black holes were studied. In this work we have explored what happens when rotation is included. As is often the case, the rotating case breaks the perfect spherical symmetry and thus reveals subtleties that were not apparent in the Schwarzschild-like case.

Firstly, the Kerr-like geometries provide a clean arena to see the aforementioned distinctions between GEVAG and EGC. We have seen that GEVAG yields a self-consistency problem across candidate geometries; its algebraic roots are interpreted as representing distinct Kerr metrics, and a double root indicates a solution-family merger instead of a degenerate horizon. The logarithmic correction to the Bekenstein-Hawking entropy serves as a concrete example, which allows us to examine the $a\to0$ two-branch limit, nonperturbative small-radius behavior, and a nonextremal H-GEVAG fold. On the other hand, a naive rotating EGC radial continuation reinterprets two algebraic roots as horizons of a \emph{single} metric.

The negative logarithmic correction case provides a complementary picture. It has only one admissible H-GEVAG outer-horizon geometry at fixed parameters, while the geometric extremality bound can extend to $a>GM$. At sufficiently high spin, the H-GEVAG temperature has a maximum as $\alpha<0$ is varied, whereas the simple-area NH temperature is monotonic. The formal fixed-$J$ heat-capacity poles of the H and NH prescriptions are different, even for comparatively small negative corrections. As with the $\alpha>0$ case, these poles should not by themselves be interpreted as phase transitions.

More importantly, the rotating first law provides an independent distinction between H-GEVAG and NH-GEVAG, while also exposing an ambiguity internal to the latter. The ambiguity arises because the infinitesimal extension away from the event horizon is not unique. A different choice leads to a different first law. This has an explicit precedent in the quantum-improved Kerr geometry \cite{Chen2022,Chen2024}. H-GEVAG yields an extra $(R/2G)\dd f'(A)$ contribution that renders the ordinary two-term first-law form nonintegrable. With the simple-area local continuation, NH-GEVAG supplies a correction that restores the two-term integrability relation and gives $E=M+C$ for arbitrary sufficiently smooth $f$ at fixed entropy-model parameters. But an off-horizon extension using proper areas of nearby Boyer--Lindquist 2-surfaces rescales the temperature by $Q^{-1}$ and generally ruins integrability. Therefore the restoration of the Kerr first law is \emph{prescription-dependent}, not a universal consequence of NH-GEVAG. Whenever $Q$ is regular and positive, the signed branch temperatures would still have the same signs, and the fold remains a zero-temperature surface in both schemes. 

The role of thermodynamic integrability in constraining rotating black-hole geometries has also been examined recently by Bhatt et al. \cite{2612.03716} within the framework of parameterized non-Kerr spacetimes. They showed that the requirement of an integrable entropy imposes nontrivial restrictions on the metric deformation functions, but does not generally determine them uniquely. Although their construction differs from the present GEVAG framework, this result illustrates the broader distinction between thermodynamic consistency and geometric uniqueness. In particular, the integrability of the simple-area NH-GEVAG prescription is not necessarily an independent evidence for the validity of the corresponding near-horizon continuation.

A natural extension is the electrically charged, nonrotating black holes of Reissner–Nordström type. Unlike the rotating case, spherical symmetry fixes the area of constant-radius surfaces to $4\pi r^2$. Like the Schwarzschild case, there is no ambiguity about how to extend the horizon area to near-horizon region. However, the incorporation of electric charge introduces additional subtleties regarding the effective gravitational coupling, horizon self-consistency, and the charged first law. The study if RN-GEVAG is therefore left for future work.

Another interesting direction is to study Kerr black holes endowed with R\'enyi entropy. Previous studies have shown that R\'enyi thermodynamics can lead to nontrivial heat-capacity structures and phase transitions even when the underlying Kerr geometry is kept unchanged \cite{1702.05341}. A consistent extended thermodynamic formulation has also been developed by promoting the R\'enyi parameter to a
thermodynamic variable, thereby obtaining the corresponding Smarr relation and first law without modifying the underlying geometry \cite{2211.05989}. More recently, Czinner and Iguchi \cite{2509.00288} constructed modified rotating black hole geometries by requiring compatibility between the thermodynamic R\'enyi temperature and the geometrical Hawking temperature. Interestingly, their minimal metric deformation coincides locally with that obtained from the simple-area prescription of NH-GEVAG for R\'enyi entropy, although the two constructions
are based on different physical premises.

It would therefore be worthwhile to investigate whether these thermodynamic features persist when the same entropy
prescription is implemented within GEVAG, where the effective gravitational coupling and the horizon geometry are modified simultaneously. It would also extend the results of Schwarzschild-R\'enyi black holes under the GEVAG framework, which we briefly reviewed in the Introduction, previously investigated in \cite{Ong2026}. 

An important issue that remains to be clarified is the nature of the conserved charges in GEVAG. In H-GEVAG, the horizon-defined effective coupling enters each stationary Kerr metric as a constant parameter, although this parameter varies across the space of solutions. Consequently, the asymptotic metric contains the combinations $G_{\mathrm{eff}}M$ and $G_{\mathrm{eff}}J$, and the corresponding ADM charges may naturally be identified with $M$ and $J$ when normalized using the effective coupling of the given solution. Nevertheless, their interpretation in \emph{dynamical} processes remains less clear. 

This distinction becomes especially relevant during Hawking evaporation, when radiation carries away energy and angular momentum while the horizon area changes. Successive stationary H-GEVAG geometries would therefore be labelled by different horizon values of $G_{\mathrm{eff}}$. The stationary construction does not prescribe a dynamical interpolation between these geometries or a propagating coupling field. In particular, for an emitted quantum of energy $\epsilon$ (which need not have nonzero rest mass), what prescription determines its gravitational source strength as the coupling changes? Is it the instantaneous $G_{\mathrm{eff}}\epsilon$, a term involving the fixed entropy-scale parameter $G\epsilon$, or something else? Due to Eq.(\ref{dmu}), the evolution of the geometric mass parameter cannot be inferred solely from a postulated loss of $M$. Energy conservation constrains the radiated energy relative to an appropriately defined black-hole energy, but does not tell us whether a particle is emitting with $\Ge \epsilon$ or $G\epsilon$. Neither does it tell us how the outgoing stress-energy coupled to geometry. The same issue arises for the angular momentum. A satisfactory treatment would require a more complete understanding of the conserved charges, their normalization, and the coupling of matter to gravity within the GEVAG framework.

The distinction between a black-hole mass parameter and its thermodynamic internal energy is not unique to GEVAG. For example, Ma and Zhao showed that certain regular black holes require a correction factor in the first law, so that the mass parameter cannot generally be identified with the thermodynamic internal energy~\cite{MaZhao2014}. The underlying mechanism differs from the present framework, but the example illustrates the importance of carefully distinguishing geometrical parameters from thermodynamic quantities. A related distinction between the metric mass parameter and thermodynamic energy arises in bumblebee gravity, where the latter has been used to formulate the energy-loss equation governing Hawking evaporation~\cite{An2024}. The precise physical interpretation of these conserved charges --- their \emph{natura occulta} --- remains to be elucidated. We leave these questions for future investigation.

\begin{acknowledgments}
Q. Qin would like to thank Dr. John Y.H. Soo for introducing him to the research of Y.C. Ong, which led to the present collaboration. Y.C. Ong thanks the School of Physics of Universiti Sains Malaysia, especially Dr. Ahmad Fairuz Omar and Dr. John Y.H. Soo, for hospitality during a visit in May 2026. Y.C. Ong also thanks the College of Physics, Nanjing University of Aeronautics and Astronautics, for supporting the visit.
\end{acknowledgments}

\clearpage
\onecolumngrid
\appendix
\section{\texorpdfstring{Notation and Conventions}{Notation and Conventions}}
\label{app:notation}
{
\noindent The following table collects the main symbols used throughout this work. Units are $\hbar=c=k_B=1$, but with $G$ left explicit. Primes on $f$ denote derivatives with respect to area, while primes on radial functions denote radial derivatives at fixed $M,a$.

\smallskip
\begingroup
\footnotesize
\setlength{\tabcolsep}{3pt}
\renewcommand{\arraystretch}{1.12}
\par\noindent\rule{\columnwidth}{0.3pt}\par\nobreak
\noindent\parbox[t]{.22\columnwidth}{\textbf{Symbol}}\hfill\parbox[t]{.75\columnwidth}{\textbf{Meaning}}\par\vspace{2pt}
\par\noindent\rule{\columnwidth}{0.3pt}\par\nobreak
\noindent\parbox[t]{.22\columnwidth}{$G$}\hfill\parbox[t]{.75\columnwidth}{Fixed entropy-normalization parameter.}\par\vspace{2pt}
\noindent\parbox[t]{.22\columnwidth}{$M,J;E$}\hfill\parbox[t]{.75\columnwidth}{Mass and angular momentum parameters; thermodynamic energy.}\par\vspace{2pt}
\noindent\parbox[t]{.22\columnwidth}{$m=GM$}\hfill\parbox[t]{.75\columnwidth}{Nominal mass in length units.}\par\vspace{2pt}
\noindent\parbox[t]{.22\columnwidth}{$\mu=\Ge M$}\hfill\parbox[t]{.75\columnwidth}{Geometric Kerr mass in length units.}\par\vspace{2pt}
\noindent\parbox[t]{.22\columnwidth}{$a=J/M$}\hfill\parbox[t]{.75\columnwidth}{Kerr rotation parameter ($a\geqslant0$).}\par\vspace{2pt}
\noindent\parbox[t]{.22\columnwidth}{$\chi=a/m$}\hfill\parbox[t]{.75\columnwidth}{Nominal dimensionless spin.}\par\vspace{2pt}
\noindent\parbox[t]{.22\columnwidth}{$\widetilde\chi=a/\mu$}\hfill\parbox[t]{.75\columnwidth}{Intrinsic (geometric) Kerr dimensionless spin.}\par\vspace{2pt}
\noindent\parbox[t]{.22\columnwidth}{$r;R$}\hfill\parbox[t]{.75\columnwidth}{Radial coordinate; selected horizon radius.}\par\vspace{2pt}
\noindent\parbox[t]{.22\columnwidth}{$R_{\rm u},R_{\rm l}$}\hfill\parbox[t]{.75\columnwidth}{Upper and lower algebraic branches.}\par\vspace{2pt}
\noindent\parbox[t]{.22\columnwidth}{$r_\pm^{(\mu)}$}\hfill\parbox[t]{.75\columnwidth}{Outer and inner roots of one fixed Kerr metric.}\par\vspace{2pt}
\noindent\parbox[t]{.22\columnwidth}{$x=R^2+a^2$}\hfill\parbox[t]{.75\columnwidth}{Horizon-area variable.}\par\vspace{2pt}
\noindent\parbox[t]{.22\columnwidth}{$A_H=4\pi x$}\hfill\parbox[t]{.75\columnwidth}{Selected horizon area ($A=A_H$ on shell).}\par\vspace{2pt}
\noindent\parbox[t]{.22\columnwidth}{$\mathcal A(r)$}\hfill\parbox[t]{.75\columnwidth}{Proper area of nearby constant-$(t,r)$ two-surfaces.}\par\vspace{2pt}
\noindent\parbox[t]{.22\columnwidth}{$S=f(A)/(4G)$}\hfill\parbox[t]{.75\columnwidth}{Generalized entropy.}\par\vspace{2pt}
\noindent\parbox[t]{.22\columnwidth}{$q=f'(A_H)$}\hfill\parbox[t]{.75\columnwidth}{Dimensionless entropy derivative.}\par\vspace{2pt}
\noindent\parbox[t]{.22\columnwidth}{$\Ge=G/q$}\hfill\parbox[t]{.75\columnwidth}{Horizon-defined effective coupling.}\par\vspace{2pt}
\noindent\parbox[t]{.22\columnwidth}{$\gamma_f=f''/f'$}\hfill\parbox[t]{.75\columnwidth}{Ratio of entropy derivatives at $A_H$.}\par\vspace{2pt}
\noindent\parbox[t]{.22\columnwidth}{$\alpha=c_1/(4\pi)$}\hfill\parbox[t]{.75\columnwidth}{Logarithmic correction (length squared).}\par\vspace{2pt}
\noindent\parbox[t]{.22\columnwidth}{$\bar\alpha=\alpha/m^2$}\hfill\parbox[t]{.75\columnwidth}{Dimensionless logarithmic correction.}\par\vspace{2pt}
\noindent\parbox[t]{.22\columnwidth}{$\delta$}\hfill\parbox[t]{.75\columnwidth}{$\delta\equiv \sqrt{m^2-a^2-\alpha}$ (logarithmic model).}\par\vspace{2pt}
\noindent\parbox[t]{.22\columnwidth}{$\mathcal F$}\hfill\parbox[t]{.75\columnwidth}{Horizon self-consistency function.}\par\vspace{2pt}
\noindent\parbox[t]{.22\columnwidth}{$\Delta_H$}\hfill\parbox[t]{.75\columnwidth}{Radial function of one fixed H-GEVAG metric.}\par\vspace{2pt}
\noindent\parbox[t]{.22\columnwidth}{$\Omega_H=a/x$}\hfill\parbox[t]{.75\columnwidth}{Horizon angular velocity.}\par\vspace{2pt}
\noindent\parbox[t]{.22\columnwidth}{$T_{\rm H}$}\hfill\parbox[t]{.75\columnwidth}{H-GEVAG Hawking temperature.}\par\vspace{2pt}
\noindent\parbox[t]{.22\columnwidth}{$T_{\rm NH}^{(A)}$}\hfill\parbox[t]{.75\columnwidth}{Signed simple-area NH temperature (also $T_{\rm NH}$).}\par\vspace{2pt}
\noindent\parbox[t]{.22\columnwidth}{$T_{\rm NH}^{(\mathcal A)}$}\hfill\parbox[t]{.75\columnwidth}{Signed self-consistent proper-area NH temperature.}\par\vspace{2pt}
\noindent\parbox[t]{.22\columnwidth}{$Q$}\hfill\parbox[t]{.75\columnwidth}{Proper-area factor $1+4\pi a^2\gamma_f/3$.}\par\vspace{2pt}
\noindent\parbox[t]{.22\columnwidth}{$C_J$}\hfill\parbox[t]{.75\columnwidth}{Formal fixed-$J$ response $T(\partial S/\partial T)_J$.}\par\vspace{2pt}
\noindent\parbox[t]{.22\columnwidth}{$\varphi;\chi_c$}\hfill\parbox[t]{.75\columnwidth}{Golden ratio; critical nominal fold spin $\varphi^{-3/2}$.}\par\vspace{2pt}
\noindent\parbox[t]{.22\columnwidth}{$\chi_{\rm emb,\pm}$}\hfill\parbox[t]{.75\columnwidth}{Nominal-spin embedding thresholds.}\par\vspace{2pt}
\noindent\parbox[t]{.22\columnwidth}{$K(\theta);\zeta$}\hfill\parbox[t]{.75\columnwidth}{Horizon Gaussian curvature; $\zeta\equiv \sqrt{1-\widetilde\chi^2}$.}\par\vspace{2pt}
\noindent\parbox[t]{.22\columnwidth}{$D_{\rm H},D_{\rm NH}$}\hfill\parbox[t]{.75\columnwidth}{Heat-capacity denominator functions in Eq.\eqref{eq:negCJ}.}\par\vspace{2pt}
\noindent\parbox[t]{.22\columnwidth}{$X,Y$}\hfill\parbox[t]{.75\columnwidth}{Isotherm axes $GM/\sqrt{|\alpha|},GJ/|\alpha|$.}\par\vspace{2pt}
\noindent\parbox[t]{.22\columnwidth}{$s,b,\Theta$}\hfill\parbox[t]{.75\columnwidth}{$R/\sqrt{\alpha},a/\sqrt{\alpha},\sqrt{|\alpha|}T$; first two for $\alpha>0$.}\par\vspace{2pt}
\par\noindent\rule{\columnwidth}{0.3pt}\par\nobreak
\endgroup
}

\twocolumngrid

\end{document}